\pdfoutput=1
\documentclass[journal,twoside]{IEEEtran}

\usepackage{amsmath,amssymb,bm}
\usepackage{graphicx}
\usepackage{booktabs}
\usepackage{makecell}
\usepackage{array}
\usepackage{xcolor}
\usepackage{url}
\usepackage[hidelinks]{hyperref}

\newcommand{\CN}{\mathcal{CN}}
\newcommand{\Cset}{\mathbb{C}}
\newcommand{\PL}{\mathrm{PL}}
\newcommand{\AL}{\mathrm{AL}}
\newcommand{\tablefont}{\def\baselinestretch{1}\footnotesize}

\newlength{\singlefigwidth}
\newlength{\widefigwidth}
\begin{document}

\title{Finite-Sample Position Protection Levels for Passive Dipole Localization Using a Seabed Electric-Field Array}

\author{Minao~Jiang, Yifan~Diao, and Weikang~Jiang%
\thanks{This research is supported by Hanjiang National Laboratory. (Corresponding author: Weikang Jiang.)}%
\thanks{Minao Jiang and Weikang Jiang are with the State Key Laboratory of Mechanical System and Vibration, Shanghai Jiao Tong University, 800 Dongchuan Road, Shanghai 200240, China (e-mail: wkjiang@sjtu.edu.cn).}%
\thanks{Yifan Diao is with the State Key Laboratory of Mechanical System and Vibration, Shanghai Jiao Tong University, 800 Dongchuan Road, Shanghai 200240, China, also with Hanjiang National Laboratory, Wuhan 430060, China, and also with Shanghai Changxing Marine Laboratory, Shanghai 201913, China.}}

\markboth{}{}
\maketitle

\begin{abstract}
Passive seabed electric-field arrays localize moving vessels from low-frequency signatures, and each report can trigger an alert. At long range, weak signals create competing likelihood lobes. Distinct tracks then produce nearly identical voltages. Conventional estimates can fall kilometers from the source with a small Fisher ellipse. A finite-sample position protection level is constructed around the variable-projection estimate. Observation windows are split in half. Fitting on each half tests candidate tracks on the other. The resulting profile-likelihood e-value eliminates the unknown complex dipole moment. Unrejected tracks form a global confidence set, and its enclosing radius defines the protection level. Any plausible distant peak stretches this radius past the alert limit, withholding unreliable reports. Such withholding lowers availability. Track distinguishability factors into signal energy and waveform decorrelation, yielding an algorithm-independent availability ceiling. This distinguishability sums across stations, exposing an intrinsic blind zone far from both arms of any L-shaped array. At intermediate range, cross-fitting requires a predictable signal-energy margin. Near the array, strong signals yield full nominal availability. Under mismatch, state-shift errors silently bias near-array estimates without raising residuals. Declared-tolerance unions and dominating-covariance whitening restore finite-sample guarantees, and a guarded block split mitigates temporal correlation. Monte Carlo simulations yield zero misleading outputs for the proposed bound under nominal and tolerated conditions. Fisher-ellipse and likelihood-ratio bounds fail frequently. Near-array availability reaches the theoretical ceiling, and the intermediate-range energy gap matches the predicted margin.
\end{abstract}


\section{Introduction}
\label{sec:introduction}

\IEEEPARstart{S}{hips} emit low-frequency underwater electromagnetic fields from shaft-rate hull--propeller corrosion currents \cite{refWang2024,refBirsan2011}. Hydrodynamic wakes and oscillating metallic structures add further induced electric fields \cite{refChen2024,refXie2024}. Dipole and multidipole models represent these magnetic and electric signatures compactly \cite{refWoloszyn2024,refWoloszyn2022}. Seabed arrays originally deployed for magnetic sensing now include electric-field channels to classify and passively localize moving vessels \cite{refHolmes2015,refAxelsson2021}. Each reported position can trigger an operational alert or cue another sensor. Low average error is therefore insufficient: every individual report needs a trustworthy error bound.

For a moving vessel, passive electric-field localization estimates position, heading, and speed under an unknown complex dipole moment. Existing estimators fall into three families: sequential trackers, matched-field or subspace methods, and global inversions. Sequential approaches track dipoles with Kalman or progressive Bayesian filters \cite{refJi2015,refSun2018}. Matched-field and subspace methods apply Bayesian inversion, multiple signal classification, or variable projection to static or moving dipoles \cite{refBirsan2006,refXu2017,refShang2025,refLiu2026}. Global schemes combine robust losses with metaheuristic searches in layered media \cite{refWang2026}. Across all three families, performance is judged by estimation accuracy. Uncertainty is described at best by root-mean-square error, the Cram\'er--Rao bound, a local Fisher-information ellipse \cite{refKay1993}, or prior-dependent Bayesian credible regions. In integrated sensing and communication networks, Fisher information similarly characterizes cooperative device-free localization limits and guides multi-node fusion \cite{refWang2026ISAC}. Local metrics presuppose convergence to the true likelihood peak, and credible regions rely on state and moment priors. Far from the array, however, attenuation flattens the likelihood surface into competing lobes. Distinct tracks then produce nearly identical electrode voltages. Consequently, a point estimate can fall kilometers from the source and still carry a small Fisher ellipse. No finite-sample error bound currently covers every individual report under an unknown dipole moment.

Satellite navigation controls false confidence through integrity monitoring. Each position report carries a protection level (PL) bounding position error at a specified risk \cite{refBlanch2015,refZhu2018}. Any report with a PL above the operational alert limit (AL) is withheld. Conventional navigation PLs rely on locally linearized Gaussian models and known receiver--satellite geometry. Passive seabed localization breaks these assumptions. Its forward model is nonlinear and multimodal, the dipole moment is unknown, and station surveys carry errors. Conformal prediction avoids linearization \cite{refVovk2005}. Its coverage holds only on average over a state distribution, however, rather than at every individual state. E-values instead provide finite-sample tests valid at every parameter value without asymptotic regularity. Under a null hypothesis, an e-value is nonnegative with expectation at most one. Markov's inequality therefore bounds its upper tail directly \cite{refVovk2021,refShafer2021}. Universal inference builds such e-values by fitting an alternative on one data subset and testing on a disjoint subset \cite{refWasserman2020}. This split-sample principle is adapted here to construct finite-sample PLs for passive electric-field localization.

Turning this principle into an operational integrity framework raises three linked technical questions.
\begin{enumerate}
\item \textit{How can each reported position error be bounded under multimodal likelihoods and an unknown dipole moment?} Section~\ref{sec:evalue} builds a split-sample profile-likelihood e-value, eliminating the dipole coefficient and testing candidate tracks globally. Enclosing the unrejected tracks around the variable-projection (VP) estimate gives a finite-sample PL. Any plausible distant peak then stretches this PL past the AL and withholds the report.
\item \textit{Once ambiguous reports are withheld, does lost availability reflect array physics or split-sample conservatism?} Section~\ref{sec:limits} separates the two causes. Two-point hypothesis testing \cite{refLehmann2005} gives an algorithm-independent availability ceiling driven by signal energy and waveform decorrelation. This ceiling exposes an intrinsic blind zone far from both arms of any L-shaped array. Outside the blind zone, a quadratic analysis isolates the intermediate-range signal-to-noise ratio (SNR) margin of data splitting.
\item \textit{At high near-array SNR, how do real deployment mismatches still break integrity, and how can guarantees be restored?} Section~\ref{sec:errors} decomposes response errors orthogonally to explain silent near-array bias without residual alarms. Declared-tolerance unions and dominating-covariance whitening then restore finite-sample guarantees, and a guarded block split mitigates temporal correlation.
\end{enumerate}

The observation model and integrity requirement are formalized in Section~\ref{sec:framework}. Sections~\ref{sec:experiments} and \ref{sec:results} evaluate all three questions on a seven-station L-shaped array. Four experimental studies cover nominal runs, elevated SNRs, 34 mismatch scenarios, and robust PLs. Deployment rules follow in Section~\ref{sec:discussion}, and conclusions appear in Section~\ref{sec:conclusions}.

\section{Problem Formulation}
\label{sec:framework}
\label{sec:model}

\subsection{Signal Model and Variable-Projection Estimate}

A horizontal electric dipole moves in conductive seawater above a horizontally layered seabed. On the seabed, $M$ stations monitor the field, each carrying three electrode pairs. Apart from the blind-zone analysis in Section~\ref{sec:blindzone-theory}, all results in Sections~\ref{sec:evalue} to \ref{sec:errors} apply to any station layout. Over a recording of duration $T$ ($t\in[0,T]$), the dipole follows a uniform straight track:
\begin{equation}
\mathbf{r}(t)=\mathbf{r}_0+v\,t\,\mathbf{u}(\theta),\qquad \mathbf{u}(\theta)=(\cos\theta,\sin\theta)^{\mathsf{T}}.
\label{eq:track}
\end{equation}
The kinematic state is $\xi=(x_0,y_0,\theta,v)$, comprising start position $\mathbf{r}_0=(x_0,y_0)^{\mathsf{T}}$, heading $\theta$, and speed $v$. All true and candidate states lie in a known bounded search domain $\mathcal{D}$ covering the surveillance region and feasible speeds. The record is split into $K$ nonoverlapping windows centered at $t_j$ ($j=1,\dots,K$). Narrowband Fourier transformation at the known source frequency yields one complex voltage amplitude per window on each of the $3M$ channels. Four nominal assumptions define the baseline model:
\begin{itemize}[\IEEEsetlabelwidth{(A4)}]
\item[(A1)] The dipole moment stays aligned with the velocity vector and keeps a constant complex amplitude over the record.
\item[(A2)] Intra-window motion is neglected, so each window response equals the frequency-domain layered-medium response at the window center.
\item[(A3)] The noise level $\sigma_0$ is known. After division by $\sigma_0$, additive noise is unit-variance circular complex Gaussian, independent across channels and windows.
\item[(A4)] Station coordinates, electrode azimuths, channel gains, source altitude, and seabed layer parameters are known to the localizer.
\end{itemize}
Stacking all $K$ windows gives an observation vector of dimension $N=3MK$:
\begin{equation}
\mathbf{y}=c\,\mathbf{h}(\xi)+\mathbf{n},\qquad \mathbf{n}\sim\CN(\mathbf{0},\mathbf{I}_N).
\label{eq:model}
\end{equation}
In \eqref{eq:model}, $\mathbf{h}(\xi)\in\Cset^{N}$ is the whitened unit-moment template. The unknown complex scalar $c\in\Cset$ combines source magnitude and phase.

The source coefficient $c$ enters \eqref{eq:model} linearly and can be eliminated analytically. For any candidate state $\xi$ and window subset $W$, minimizing the residual norm over $c$ yields the least-squares coefficient
\begin{equation}
\hat{c}_W(\xi)=\frac{\mathbf{h}_W(\xi)^{\mathsf{H}}\mathbf{y}_W}{\lVert\mathbf{h}_W(\xi)\rVert^{2}}.
\label{eq:chat}
\end{equation}
Here, the subscript $W$ restricts vectors to the windows in $W$. Substituting \eqref{eq:chat} gives the profile score, equal to the template-captured energy $\lVert\mathbf{y}_W\rVert^{2}-\lVert\mathbf{y}_W-\hat{c}_W\mathbf{h}_W\rVert^{2}$:
\begin{equation}
C_W(\xi)=\frac{\left|\mathbf{h}_W(\xi)^{\mathsf{H}}\mathbf{y}_W\right|^{2}}{\lVert\mathbf{h}_W(\xi)\rVert^{2}} .
\label{eq:profile}
\end{equation}
For the full record, the subscript is omitted and the score is written $C(\xi)$. Maximizing $C(\xi)$ over $\xi\in\mathcal{D}$ yields the VP point estimate $\hat{\xi}=(\hat{\mathbf{z}},\hat{\theta},\hat{v})$ \cite{refGolub2003}.

\subsection{Integrity Requirement and Protection Level}

Alongside the start-position estimate $\hat{\mathbf{z}}$, the localizer reports a protection level $\PL\in(0,\infty]$. Setting $\PL=\infty$ marks the report as unavailable. An output is misleading if the true position error exceeds the bound, $\lVert\hat{\mathbf{z}}-\mathbf{r}_0\rVert>\PL$. At target integrity risk $\alpha\in(0,1)$, $\alpha$-integrity requires this failure probability to stay at or below $\alpha$ for every state $\xi\in\mathcal{D}$ and coefficient $c\in\Cset$:
\begin{equation}
P_{\xi,c}\big(\lVert\hat{\mathbf{z}}-\mathbf{r}_0\rVert>\PL\big)\le\alpha .
\label{eq:requirement}
\end{equation}
Given an operational alert limit AL, two events govern performance. A report is available if $\PL\le\AL$, with availability $P(\PL\le\AL)$. Hazardously misleading information (HMI) occurs if an available report has a position error exceeding the alert limit, $\PL\le\AL<\lVert\hat{\mathbf{z}}-\mathbf{r}_0\rVert$. Principal symbols are listed in Table~\ref{tab:symbols}.

\begin{table}[!t]
\centering
\caption{Main Symbols}
\label{tab:symbols}
\tablefont
\begin{tabular}{@{}>{\raggedright\arraybackslash}p{0.27\linewidth}>{\raggedright\arraybackslash}p{0.67\linewidth}@{}}
\toprule
Symbol & Meaning \\
\midrule
$\xi=(x_0,y_0,\theta,v)\in\mathcal{D}$ & state: start position, heading, and speed in search domain $\mathcal{D}$ \\
$\mathbf{r}_0$, $\hat{\mathbf{z}}$ & true and estimated start positions \\
$c$ & complex source coefficient (moment magnitude and phase) \\
$\mathbf{y}$, $\mathbf{h}(\xi)$ & whitened data and whitened unit-moment response \\
$M$, $K$, $N$ & numbers of stations, windows, and complex samples \\
$W$, $W_1$, $W_2$ & window subset, and the two halves of the data \\
$C_W(\xi)$ & profile score on window subset $W$ \\
$A_k$ & cross-fit gain of half $k$ \\
$E(\xi)$ & cross-fit e-value \\
$\mathcal{C}(\mathbf{y})$ & confidence set \\
PL, AL, $\alpha$ & protection level, alert limit, integrity risk \\
$U(A,B)$ & squared signal separation between two hypotheses \\
$\gamma_A$, $\rho_{AB}$ & signal energy and correlation of two responses \\
$Q^{*}$ & largest single-station separation along the arms \\
$p$ & number of real parameters fitted on each half ($p=6$) \\
$\mathbf{d}_k$, $\bm{\Pi}_k$ & response error and projector onto its state-shift part \\
$\kappa_k$, $\gamma_{\mathrm{c},k}$ & relative biasing error and critical onset SNR \\
$\Delta$, $R_p$, $R_a$ & tolerance set, and position and azimuth tolerances \\
$\bm{\Sigma}_k$, $\bm{\Sigma}'_k$ & true noise covariance and applied whitening covariance \\
$R_{\min}$ & distance from the track midpoint to the nearest station \\
\bottomrule
\end{tabular}
\end{table}

\section{Finite-Sample Protection Level}
\label{sec:evalue}

\begin{figure*}[!t]
\centering
\includegraphics[width=\textwidth]{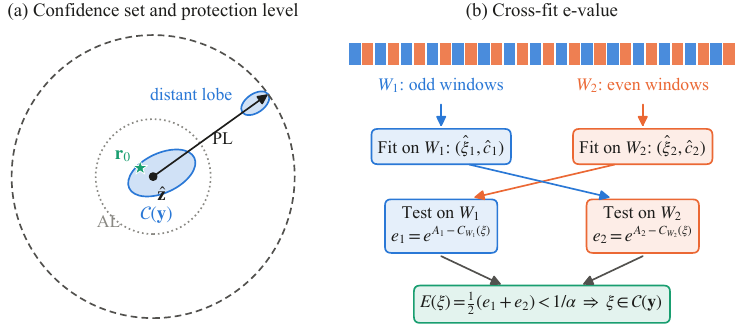}
\caption{Construction of the protection level from (a) the enclosing radius of the confidence set around the VP estimate and (b) the cross-fit e-value (schematic).}
\label{fig:method}
\end{figure*}

Local uncertainty ellipses examine likelihood curvature only around $\hat{\mathbf{z}}$ and ignore competing distant lobes. To overcome this limitation, a global confidence set $\mathcal{C}(\mathbf{y})$ is constructed to cover the true state $\xi^{*}$ with probability at least $1-\alpha$. The PL is defined as the smallest radius around $\hat{\mathbf{z}}$ enclosing the start positions of all tracks in $\mathcal{C}(\mathbf{y})$ (Fig.~\ref{fig:method}(a)). A misleading output ($\lVert\hat{\mathbf{z}}-\mathbf{r}_0\rVert>\PL$) can then occur only if $\xi^{*}$ falls outside $\mathcal{C}(\mathbf{y})$. Covering $\xi^{*}$ in $\mathcal{C}(\mathbf{y})$ thus directly guarantees $\alpha$-integrity. Equally important, any unrejected distant lobe automatically stretches the PL past the AL and withholds the unreliable report without altering $\hat{\mathbf{z}}$.

Testing candidate tracks on the same data used to fit $\hat{\xi}$ overfits noise peaks and breaks finite-sample calibration. Instead, the windows are split into two disjoint subsets, $W_1$ and $W_2$ (Fig.~\ref{fig:method}(b)). Under the nominal even/odd split, $W_1$ and $W_2$ hold the odd- and even-indexed windows, respectively. Separate VP estimation on each subset yields two independent half-sample fits, $(\hat{\xi}_1,\hat{c}_1)$ and $(\hat{\xi}_2,\hat{c}_2)$, with $\hat{c}_k=\hat{c}_{W_k}(\hat{\xi}_k)$. For $(k,k')\in\{(1,2),(2,1)\}$, the cross-fit gain
\begin{equation}
A_k=\lVert\mathbf{y}_{W_k}\rVert^{2}-\big\lVert\mathbf{y}_{W_k}-\hat{c}_{k'}\,\mathbf{h}_{W_k}(\hat{\xi}_{k'})\big\rVert^{2}
\label{eq:Ak}
\end{equation}
measures how much data energy in $W_k$ is predicted by the track fitted on the opposite subset $W_{k'}$. For any candidate state $\xi$, the cross-fit e-value averages the two held-out tests:
\begin{equation}
E(\xi)=\tfrac{1}{2}\big[e^{A_1-C_{W_1}(\xi)}+e^{A_2-C_{W_2}(\xi)}\big].
\label{eq:evalue}
\end{equation}

The mechanism of \eqref{eq:evalue} is straightforward. Each exponent $A_k-C_{W_k}(\xi)$ compares the $W_k$ energy explained by the out-of-sample fit with the maximum energy explained by $\xi$. Suppose $\xi$ is a false distant track with poor data fit. The out-of-sample gain $A_k$ then greatly exceeds $C_{W_k}(\xi)$, driving $E(\xi)$ above $1/\alpha$ and rejecting $\xi$. Conversely, an indistinguishable competing trajectory achieves $C_{W_k}(\xi)$ close to $A_k$. Its e-value $E(\xi)$ stays small, keeping $\xi$ inside $\mathcal{C}(\mathbf{y})$ and expanding the PL if $\xi$ lies far from $\hat{\mathbf{z}}$.

Formally, each exponential term $e_k(\xi)=e^{A_k-C_{W_k}(\xi)}$ is a profile likelihood ratio on subset $W_k$. Its numerator evaluates the Gaussian density at the fixed out-of-sample prediction $\hat{c}_{k'}\mathbf{h}_{W_k}(\hat{\xi}_{k'})$. Its denominator maximizes the density at $\xi$ over the unknown coefficient $c$. Under subset independence (A3), every true state $\xi^{*}$ and unknown coefficient $c^{*}$ satisfy
\begin{equation}
\mathbb{E}\big[E(\xi^{*})\big]\le1,\qquad P\big(\xi^{*}\notin\mathcal{C}(\mathbf{y})\big)\le\alpha,
\label{eq:guarantee}
\end{equation}
for $\mathcal{C}(\mathbf{y})=\{\xi:E(\xi)<1/\alpha\}$. Conditioned on the opposite half, each profile likelihood ratio has expectation at most one. Markov's inequality then bounds noncoverage directly by $\alpha$ without asymptotic approximations (proof in Appendix~\ref{app:proofs}).

On a finite grid $\mathcal{R}$, define the minimum e-value over candidate start positions $\mathbf{r}_0(\xi)$ at least distance $r$ from $\hat{\mathbf{z}}$:
\begin{equation}
e_{\min}(r)=\inf_{\xi\in\mathcal{D}:\ \lVert\mathbf{r}_0(\xi)-\hat{\mathbf{z}}\rVert\ge r}E(\xi).
\label{eq:sup}
\end{equation}
The protection level is the smallest grid radius rejecting every exterior trajectory:
\begin{equation}
\PL=\min\{r\in\mathcal{R}:\ e_{\min}(r)\ge 1/\alpha\}.
\label{eq:pl}
\end{equation}
An output is marked unavailable ($\PL=\infty$) if $\hat{\xi}\notin\mathcal{C}(\mathbf{y})$ or if no grid radius qualifies. This check keeps reported positions consistent with $\mathcal{C}(\mathbf{y})$ and prevents a spurious finite PL if $\mathcal{C}(\mathbf{y})$ is empty. If $\xi^{*}\in\mathcal{C}(\mathbf{y})$, then $\lVert\hat{\mathbf{z}}-\mathbf{r}_0\rVert\le\PL$ holds trivially for $\PL=\infty$ and by \eqref{eq:pl} for finite $\PL$. Guarantee \eqref{eq:guarantee} therefore directly yields \eqref{eq:requirement}. Reliable evaluation of \eqref{eq:sup} requires global optimization to locate distant lobes. The multistart log-domain sweep and independent checks are detailed in Appendix~\ref{app:search}.

\section{Limits of Availability}
\label{sec:limits}

Withholding ambiguous reports eliminates false confidence, but it lowers availability far from the array. Assessing this trade-off requires separating unavoidable physical array limits from split-sample conservatism.

\subsection{Upper Bound on Availability}
\label{sec:converse}

Consider two fully specified hypotheses, $A=(\xi_A,c_A)$ and $B=(\xi_B,c_B)$, with start positions more than $2\,\AL$ apart. No reported position can lie within AL of both $\mathbf{r}_{0,A}$ and $\mathbf{r}_{0,B}$ simultaneously. An available output ($\PL\le\AL$) accurate under $A$ is therefore misleading under $B$. By \eqref{eq:requirement}, such outputs occur under $B$ with probability at most $\alpha$. If $A$ and $B$ generate nearly identical voltages, available outputs must also be rare under $A$.

Under the whitened model \eqref{eq:model}, distinguishability between $A$ and $B$ is governed by their squared mean separation (equal to the Kullback--Leibler divergence in nats):
\begin{equation}
U(A,B)=\big\lVert c_A\mathbf{h}(\xi_A)-c_B\mathbf{h}(\xi_B)\big\rVert^{2} .
\label{eq:U}
\end{equation}
Condition \eqref{eq:requirement} holds for every complex dipole coefficient $c_B$. Minimizing \eqref{eq:U} over $c_B$ thus yields the tightest two-point separation between states $\xi_A$ and $\xi_B$:
\begin{equation}
U=\gamma_A\big(1-|\rho_{AB}|^{2}\big).
\label{eq:U-factor}
\end{equation}
In \eqref{eq:U-factor}, $\gamma_A=|c_A|^{2}\lVert\mathbf{h}(\xi_A)\rVert^{2}$ is the total signal energy (summed sample SNR) of state $A$. The factor $\rho_{AB}=\mathbf{h}(\xi_A)^{\mathsf{H}}\mathbf{h}(\xi_B)/(\lVert\mathbf{h}(\xi_A)\rVert\,\lVert\mathbf{h}(\xi_B)\rVert)$ denotes the normalized template correlation. This factorization separates source and geometric effects cleanly. Source strength and noise variance enter solely through $\gamma_A$. In contrast, array layout and track geometry enter through both $\gamma_A$ and waveform decorrelation $1-|\rho_{AB}|^{2}$. Raising the SNR by a factor $G$ multiplies every separation $U$ by $G$ and leaves $\rho_{AB}$ unchanged.

By the Neyman--Pearson lemma, availability at $A$ is bounded for every localizer satisfying \eqref{eq:requirement} under both hypotheses:
\begin{equation}
P_A(\PL\le\AL)\le\alpha+\Phi\!\left(\sqrt{2U(A,B)}-z_{1-\alpha}\right).
\label{eq:converse}
\end{equation}
Here $\Phi$ is the standard normal distribution function, and $z_{1-\alpha}=\Phi^{-1}(1-\alpha)$ (proof in Appendix~\ref{app:proofs}). As $U\to0$, this upper bound collapses to $2\alpha$ for indistinguishable hypotheses. At $\alpha=0.05$, the ceiling \eqref{eq:converse} drops below 100\% once $\Phi(\sqrt{2U}-z_{0.95})<0.95$, or $U<2z_{0.95}^{2}=5.41\text{~nat}$. Equivalently, non-HMI availability falls below $1-\alpha=95\%$. State pairs with $U<5.41\text{~nat}$ are therefore termed blocked.

A single competitor $B$ restricts ambiguity on only one side of $A$. In practice, a valid localizer must guard against multiple false tracks $B_1,\dots,B_J$ starting beyond $2\,\AL$ from $A$ in different directions. Condition \eqref{eq:requirement} holds under every $B_j$, and hence under their equal-weight mixture $\bar{P}_B=\frac{1}{J}\sum_{j=1}^{J}P_{B_j}$. Availability then satisfies
\begin{equation}
P_A(\PL\le\AL)\le\alpha+\beta_{\mathrm{mix}}.
\label{eq:mixture}
\end{equation}
In \eqref{eq:mixture}, $\beta_{\mathrm{mix}}$ is the level-$\alpha$ power of the Neyman--Pearson test between $\bar{P}_B$ and $P_A$ (proof in Appendix~\ref{app:proofs}). The lowest bound across all evaluated single competitors and mixtures defines the availability ceiling.

\subsection{Blind Zone of L-Shaped Arrays}
\label{sec:blindzone-theory}

Under independent noise across stations (A3), separation \eqref{eq:U} sums directly over stations. Consider any $M$-station L-shaped array along perpendicular arms $\mathcal{L}$ on the nonnegative $x$- and $y$-axes, with identical three-electrode stations at positions $s_m\in\mathcal{L}$ and orientations $\psi_m$. For any pair $(A,B)$ with start positions more than $2\,\AL$ apart,
\begin{equation}
U(A,B)=\sum_{m=1}^{M}U_{1}(A,B;s_m,\psi_m)\le M\,Q^{*}.
\label{eq:blindzone}
\end{equation}
In \eqref{eq:blindzone}, $U_1$ is the single-station separation, and $Q^{*}=\sup_{s\in\mathcal{L},\,\psi}U_{1}(A,B;s,\psi)$ is its maximum along the arms. For $M\,Q^{*}<5.41\text{~nat}$, the pair is blocked for every $M$-station placement on $\mathcal{L}$ and every valid localizer.

Inequality \eqref{eq:blindzone} exposes an intrinsic geometric blind zone. In the first quadrant ($x_0,y_0\ge0$), the distance to the nearest arm is $\min(x_0,y_0)$. Far from both arms, steep attenuation drives $Q^{*}$ below $5.41/M$, blocking any layout of $M$ stations on the arms. Raising the SNR by a factor $G$ has the same effect on $M\,Q^{*}$ as deploying $G$ times as many stations, pushing this blind zone outward.

\subsection{Cost of the Finite-Sample Guarantee}
\label{sec:cost}

Outside the blind zone, cross-fitting still requires more signal energy than the asymptotic Wilks region for 2-D position, $\{\xi:C(\hat{\xi})-C(\xi)<\chi^{2}_{2}(1-\alpha)/2\}$ \cite{refWilks1938}. Two split-sample effects create this margin. First, fitting $p=6$ real parameters on each half (two for $c$ and four for $\xi$) introduces out-of-sample prediction error. Second, splitting the record halves the separation per subset. In the locally quadratic regime, profiling $c$ on $W_k$ and predicting $W_k$ from $W_{k'}$ lower the mean log e-value at $\xi^{*}$ to
\begin{equation}
\mathbb{E}\big[\log e_k(\xi^{*})\big]\approx-\big(1+p/2\big).
\label{eq:cost-truth}
\end{equation}
Let $U(\xi)$ denote the separation \eqref{eq:U-factor} between $\xi^{*}$ and a competing state $\xi$. Under the even/odd split, each half carries about $U(\xi)/2$. Rejecting $\xi$ ($e_1+e_2\ge2/\alpha$) therefore requires approximately
\begin{equation}
U(\xi)\gtrsim2\big[1+p/2+\log(1/\alpha)\big].
\label{eq:cost}
\end{equation}
Both \eqref{eq:cost-truth} and \eqref{eq:cost} are derived in Appendix~\ref{app:proofs}.

At $\alpha=0.05$ and $p=6$, the threshold is 14.0~nat, versus $\chi^{2}_{2}(0.95)/2=3.0$~nat for the Wilks region. In the local regime, $U(\xi)$ scales quadratically with position offset and linearly with $|c|^{2}$. Consequently, the cross-fit set is $(14.0/3.0)^{1/2}\approx2.2$ times wider than the Wilks region. Matching the Wilks width therefore requires 6.7~dB more signal energy.

Operating ranges thus separate into three distinct regimes. Near the array, local separation at distance $\AL$ exceeds 14.0~nat. Both the Wilks and cross-fit sets then reject competitors without availability loss. At intermediate range (3.0--14.0~nat at distance $\AL$), the Wilks set excludes local competitors, but cross-fitting retains them. Far from the array, even separations beyond $2\,\AL$ fall below the 5.41-nat limit of \eqref{eq:converse}. Physical attenuation then restricts every valid localizer.

\section{Robustness to Model Errors}
\label{sec:errors}

As shown in Section~\ref{sec:limits}, abundant signal energy drives nominal availability to 100\% near the array. In real seabed deployments, however, assumptions (A1), (A3), and (A4) never hold exactly. First-order intra-window motion errors average out symmetrically around window centers, making (A2) secondary. Medium conductivity, seabed layering, station surveys, channel gains, dipole alignment, and noise correlations all deviate from the idealized model. Paradoxically, high-SNR near-array reports are the first to fail under such mismatches, often silently without raising fitting residuals. This mechanism is diagnosed below, followed by three targeted defenses.

\subsection{Response Errors and Silent Near-Array Coverage Loss}
\label{sec:mismatch-theory}

\begin{figure}[!t]
\centering
\includegraphics[width=\singlefigwidth]{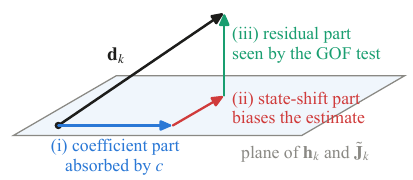}
\caption{Orthogonal decomposition \eqref{eq:split} of a response error into coefficient, state-shift, and residual parts (schematic).}
\label{fig:split}
\end{figure}

Let $\mathbf{h}_k=\mathbf{h}_{W_k}(\xi^{*})$ be the nominal template on subset $W_k$ at the true state. Suppose the physical array produces $\tilde{\mathbf{h}}_k=\mathbf{h}_k+\mathbf{d}_k$ under nominal noise (A3). Any response error $\mathbf{d}_k$ acts on localization in only three orthogonal ways (Fig.~\ref{fig:split}). First, it can point along $\mathbf{h}_k$ and be absorbed harmlessly into the unknown coefficient $c$. Second, it can mimic a small trajectory shift, biasing the estimate without raising the fitting residual. Third, it can lie orthogonal to all nearby tracks, raising the residual and alerting a goodness-of-fit (GOF) check.

Formally, write $\mathbf{J}_k=\partial\mathbf{h}_{W_k}(\xi^{*})/\partial\xi^{\mathsf{T}}$ for the state Jacobian, and let $\mathbf{P}^{\perp}_k$ project orthogonally onto the complex complement of $\mathbf{h}_k$. Let $\bm{\Pi}_k$ project onto the real column span of $\tilde{\mathbf{J}}_k=\mathbf{P}^{\perp}_k\mathbf{J}_k$ (explicit form in Appendix~\ref{app:proofs}). Vector $\mathbf{d}_k$ then admits the orthogonal decomposition
\begin{equation}
\mathbf{d}_k=(\mathbf{I}-\mathbf{P}^{\perp}_k)\mathbf{d}_k+\bm{\Pi}_k\mathbf{d}_k+\mathbf{d}^{\mathrm{res}}_k,
\label{eq:split}
\end{equation}
with residual component $\mathbf{d}^{\mathrm{res}}_k=\mathbf{P}^{\perp}_k\mathbf{d}_k-\bm{\Pi}_k\mathbf{d}_k$:
\begin{enumerate}
\item \textit{Coefficient part $(\mathbf{I}-\mathbf{P}^{\perp}_k)\mathbf{d}_k$:} This part lies along $\mathbf{h}_k$ and is absorbed harmlessly into $\hat{c}_k$. In particular, any per-half (or global) common complex scaling $\tilde{\mathbf{h}}_k=g_k\mathbf{h}_k$ enters only through $g_kc^{*}$ and preserves \eqref{eq:guarantee} exactly.
\item \textit{State-shift part $\bm{\Pi}_k\mathbf{d}_k=\tilde{\mathbf{J}}_k\Delta\xi$:} This part mimics a first-order track shift $\Delta\xi$ (Appendix~\ref{app:proofs}), as in classical array sensitivity analysis \cite{refFriedlander1990,refViberg1994}. Crucially, $\Delta\xi$ biases the point estimate independently of the SNR and leaves the fitting residual unchanged.
\item \textit{Residual part $\mathbf{d}^{\mathrm{res}}_k$:} This component raises the fitting residual and is the sole part visible to a GOF test.
\end{enumerate}
An identical decomposition applies to the full-record response error.

The same state-shift part drives silent coverage loss of $\mathcal{C}(\mathbf{y})$, and higher SNR accelerates failure rather than preventing it. Under model mismatch, misspecification-robust universal inference covers the shifted state $\xi^{*}+\Delta\xi$ \cite{refPark2026}. Operational integrity \eqref{eq:requirement}, however, requires covering the true physical position $\mathbf{r}_0$. Under the even/odd split, both halves observe the same shifted trajectory. To first order, the out-of-sample fit on $W_{k'}$ absorbs both the coefficient and state-shift parts of $\mathbf{d}_k$, leaving only $\mathbf{d}^{\mathrm{res}}_k$. At $\xi^{*}$, however, profiling over $c$ absorbs only the coefficient part. Unabsorbed state-shift energy therefore raises $\log e_k(\xi^{*})$ on average by
\begin{equation}
\Delta\log e_k\approx|c^{*}|^{2}\lVert\bm{\Pi}_k\mathbf{d}_k\rVert^{2}=\gamma_k\kappa_k^{2} .
\label{eq:loge-rise}
\end{equation}
Equation \eqref{eq:loge-rise} is derived in Appendix~\ref{app:proofs}. Here $\gamma_k=|c^{*}|^{2}\lVert\mathbf{h}_k\rVert^{2}$ is the half-record signal energy, and $\kappa_k=\lVert\bm{\Pi}_k\mathbf{d}_k\rVert/\lVert\mathbf{h}_k\rVert$ is the SNR-independent relative biasing error.

True-state coverage fails once $e_1+e_2\ge2/\alpha$, and either half alone triggers rejection at $e_k\ge2/\alpha$. Under \eqref{eq:cost-truth}, the nominal mean sits near $-(1+p/2)=-4$~nat. Upper-tail noise fluctuations begin triggering rejection once the biasing energy $\gamma_k\kappa_k^{2}$ reaches the onset scale $\log(2/\alpha)$ (3.7~nat at $\alpha=0.05$). This scale defines the critical onset SNR
\begin{equation}
\gamma_{\mathrm{c},k}=\log(2/\alpha)/\kappa_k^{2} .
\label{eq:critical-snr}
\end{equation}
True-state coverage drops to 50\% once $\gamma_k\kappa_k^{2}$ overcomes both the nominal offset and the threshold, reaching $1+p/2+\log(1/\alpha)=7.0$~nat (at $p=6$, $\alpha=0.05$). Higher SNR contracts the nominal confidence set, but the physical bias $\Delta\xi$ stays fixed. Consequently, coverage fails once $\gamma_k$ surpasses $\gamma_{\mathrm{c},k}$. High-SNR near-array reports thus carry the smallest nominal PLs and fail silently first.

\subsection{Robust Protection Levels Under Model Errors}
\label{sec:robust}

Residual GOF checks detect neither state-shift bias nor correlated noise. Protection must therefore be built directly into the confidence set. Three modifications repair the three broken nominal assumptions of Section~\ref{sec:framework}, each trading availability for robustness.

\textit{State-shift errors from uncertain geometry (A4) and dipole misalignment (A1).} Station position offsets $\mathbf{p}_s$ and electrode azimuth errors $a_s$ ($s=1,\dots,M$) are collected into $\delta$. Survey precision is represented by the declared tolerance set
\begin{equation}
\Delta=\big\{\delta:\ \lVert\mathbf{p}_s\rVert_{\infty}\le R_p,\ |a_s|\le R_a,\ s=1,\dots,M\big\}.
\label{eq:tolerance}
\end{equation}
Let $E(\xi;\delta)$ denote \eqref{eq:evalue} evaluated with denominator templates perturbed by $\delta$. Nominal geometry is retained for the out-of-sample fits in \eqref{eq:Ak}. The geometry-robust union keeps every trajectory unrejected under at least one tolerated geometry:
\begin{equation}
\mathcal{C}_{\mathrm{rob}}(\mathbf{y})=\Big\{\xi:\ \min_{\delta\in\Delta}E(\xi;\delta)<1/\alpha\Big\}.
\label{eq:union}
\end{equation}
Enclosing $\mathcal{C}_{\mathrm{rob}}(\mathbf{y})$ via \eqref{eq:pl} yields the robust PL. Under true deployment error $\delta^{*}$, noncoverage satisfies
\begin{equation}
P\big(\xi^{*}\notin\mathcal{C}_{\mathrm{rob}}(\mathbf{y})\big)\le\alpha+P(\delta^{*}\notin\Delta)
\label{eq:robust-coverage}
\end{equation}
(proof in Appendix~\ref{app:proofs}, with inner optimization over $\Delta$ detailed in Appendix~\ref{app:search}). Bound \eqref{eq:robust-coverage} extends directly to any bounded template perturbation, including station gains, layer depths, and horizontal dipole misalignment $\varphi$ [violating (A1)]. With unit-moment templates $\mathbf{h}_{\parallel}$ and $\mathbf{h}_{\perp}$ along and across the velocity, $\mathbf{h}(\varphi)=\cos\varphi\,\mathbf{h}_{\parallel}+\sin\varphi\,\mathbf{h}_{\perp}$.

\textit{Noise-scale and spatial-correlation errors (A3).} Assume circular complex Gaussian noise, independent between subsets. Let $\bm{\Sigma}_k$ denote its true pre-whitening covariance on subset $W_k$. Suppose subset $W_k$ is whitened by a Hermitian positive definite matrix $\bm{\Sigma}'_k$ instead of $\sigma_0^{2}\mathbf{I}$. Under the dominating-covariance condition
\begin{equation}
\bm{\Sigma}_k\preceq\bm{\Sigma}'_k,\qquad k=1,2,
\label{eq:dominating}
\end{equation}
guarantee \eqref{eq:guarantee} remains valid for all $(\xi^{*},c^{*})$ (proof in Appendix~\ref{app:proofs}). Upper-bounding $\sigma_0$ or whitening spatially coherent background noise with a dominating matrix thus preserves integrity at the cost of lower availability. In contrast, underestimated noise variance or channel variances exceeding $\sigma_0^{2}$ violate \eqref{eq:dominating}.

\textit{Temporal correlation between windows (A3).} Inter-window correlation breaks the independence of interleaved subsets. For even $K$, a guarded block split instead sets $W_1=\{1,\dots,K/2-1\}$ and $W_2=\{K/2+2,\dots,K\}$, discarding the two central windows. This gap restores exact cross-subset independence for finite-memory noise of lag at most two. Under persistent first-order autoregressive [AR(1)] noise with adjacent-window correlation $\rho$, this gap suppresses cross-subset correlation from $\rho$ to $\rho^{3}$ at the cost of half-track fitting. Within-block temporal correlation remains in both cases. Pairing the block split with within-block dominating whitening \eqref{eq:dominating} therefore restores a strict finite-sample guarantee for finite-memory noise of lag at most two. Under persistent AR(1) noise, residual cross-subset correlation $\rho^{3}$ still violates exact subset independence, making the block split a practical mitigation. Tolerance unions \eqref{eq:union} can also be built directly on this block split for joint protection against state-shift bias and inter-window correlation.

\section{Numerical Experiments}
\label{sec:experiments}

\begin{figure}[!t]
\centering
\includegraphics[width=\singlefigwidth]{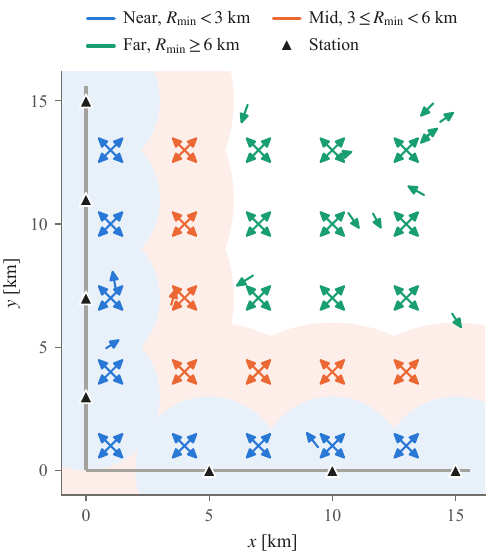}
\caption{L-shaped array and the 300-s tracks of the 115 Monte Carlo states, colored by distance band.}
\label{fig:geometry}
\end{figure}

Four experimental studies test the complete framework on a seven-station L-shaped seabed array (Fig.~\ref{fig:geometry}, Table~\ref{tab:parameters}). Specifically, they evaluate nominal integrity, availability limits and split-sample cost, silent near-array mismatch breakdown, and robust defenses. The deep-water half-space represents a deeply submerged source with the sea surface several 252-m skin depths above the source and array. Shallow-water air interfaces and unknown source depths remain future extensions. Layered-earth fields are computed with empymod \cite{refWerthmuller2017} and integrated along each electrode by four-point Gauss--Legendre quadrature. The 30 windows are centered at $t_j=10j-5$~s.

\begin{table}[!t]
\centering
\caption{Array, Medium, Source, and Observation Parameters}
\label{tab:parameters}
\tablefont
\begin{tabular}{@{}>{\raggedright\arraybackslash}p{0.2\linewidth}>{\raggedright\arraybackslash}p{0.74\linewidth}@{}}
\toprule
Item & Value \\
\midrule
Stations & $(0,3)$, $(0,7)$, $(0,11)$, $(0,15)$, $(5,0)$, $(10,0)$, $(15,0)$~km \\
Electrodes & three pairs per station, $\ell=144$~m, centered at the station ($\pm72$~m) at $0^\circ$, $120^\circ$, $240^\circ$, 1~m above the seabed \\
Seawater & deep-water half-space (no air interface), conductivity 4~S/m, relative permittivity 80 \\
Seabed & resistivities 1, 30, 300, and 1000~$\Omega\cdot$m over thicknesses 100, 500, 2000, and 4000~m above a $10^{4}$-$\Omega\cdot$m basement \\
Source & 1-Hz horizontal electric dipole along the velocity, 100~m above the seabed, $|c|=1000$~A$\cdot$m with random phase, unknown to the localizer \\
Track & straight in $\mathcal{D}=[0,15\text{~km}]^{2}\times[0,2\pi)\times[2.06,3.09]\text{~m/s}$ (4--6~kn) \\
Observation & $K=30$ windows of 10~s (300~s), $N=630$ complex samples \\
Noise & $\CN(0,\sigma_0^{2})$ per window and channel, $\sigma_0=2.63\times10^{-8}$~V (0.18~nV/m over the electrode length) \\
PL grid & 0.1, 0.2, 0.3, 0.4, 0.5, 0.6, 0.75, 1, 1.25, 1.5, 2, 3, 5, 8, 12~km \\
Integrity & $\alpha=0.05$ and 0.01, with $\AL=0.5$ and 1~km \\
\bottomrule
\end{tabular}
\end{table}

\textit{Nominal study and availability limits.} Nominal integrity is tested across 115 source states (14\,500 Monte Carlo runs total, Fig.~\ref{fig:geometry}) under independent noise and uniform random phases. Runs are grouped by nearest-station midpoint distance $R_{\min}$ into near ($<3$~km), mid (3--6~km), and far ($\ge6$~km) bands. Section~\ref{sec:nominal} further subdivides the far band into 6--9~km and $\ge9$~km. Each VP estimate is evaluated with the proposed PL alongside two conventional baselines. The Fisher baseline is the ungridded semimajor axis of the 95\% profile position covariance ellipse at $(\hat{\xi},\hat{c})$. In contrast, both the Wilks PL for $\{\xi: C(\hat{\xi})-C(\xi)<\chi^{2}_{2}(0.95)/2\}$ \cite{refWilks1938} and the proposed PL are evaluated on the finite grid $\mathcal{R}$ (0.1-km floor). Proportions are reported with Wilson 95\% intervals \cite{refWilson1927}. To test the limits of Section~\ref{sec:limits}, blind-zone bound \eqref{eq:blindzone} is evaluated on a 7200-state grid using 1.1-km axis shifts (exceeding $2\,\AL=1$~km). Fixing $c_B=c_A$ only overestimates $U$, making the blocked region conservative. Availability ceilings from \eqref{eq:converse} and \eqref{eq:mixture} are computed at all 115 states. Dictionary search settings and draw counts are detailed in Appendix~\ref{app:search}.

\textit{Paired SNR-scaling, mismatch, and robust PL studies.} To isolate SNR scaling and model errors cleanly, 38 paired scenarios of 1370 runs each share the noise and phase realizations of reference M0 (Table~\ref{tab:scenarios}). These comprise M0, three SNR-scaling cases (P6--P20), and 34 mismatch scenarios. Section~\ref{sec:mismatch} evaluates 30 mismatch cases, and Section~\ref{sec:robust-results} evaluates A1--A2 and R1--R2 with their dedicated defenses. Seawater conductivity shifts (C1, C2) reflect natural temperature and salinity variations \cite{refTyler2017}. Scenarios C4 and C5 scale the resistivities of all seabed layers below the 100-m sediment, including the basement. Geometry and gain perturbations use root-mean-square (RMS) levels. Noise scenarios scale the noise standard deviation by 1.25--2 (N1--N3) or draw log-uniform channel multipliers on $[0.5,2]$, preserving total power (N4). Scenarios N5 and N6 introduce AR(1) and Student-$t$ noise with marginal variance preserved at $\sigma_0^{2}$. In R1 and R2, each window sums independent sensor noise with an equal-power isotropic 2-D horizontal background field projected onto the electrodes (marginal variance $\sigma_0^{2}$ per channel). Denote the largest eigenvalue of $\bm{\Sigma}_k$ by $\lambda_{\max}$. This background field is spatially uniform in R1 ($\lambda_{\max}=5.75\sigma_0^{2}$), and its spatial correlation decays as $\exp(-d/5~\mathrm{km})$ with station spacing $d$ in R2 ($\lambda_{\max}=2.10\sigma_0^{2}$). To test \eqref{eq:split}, unabsorbed energy $E_{\perp,k}=|c^{*}|^{2}\lVert\mathbf{P}^{\perp}_k\mathbf{d}_k\rVert^{2}$ (full-record $E_{\perp}$), biasing energy $|c^{*}|^{2}\lVert\bm{\Pi}_k\mathbf{d}_k\rVert^{2}$, and first-order shifts $\Delta\xi$ are recorded. Residual monitoring applies a $\chi^{2}$ GOF test (significance level $10^{-3}$, $2N-p=1254$ degrees of freedom) to $2R$, with $R=\lVert\mathbf{y}\rVert^{2}-C(\hat{\xi})$. The same observations are then reprocessed using guarded block splitting, 3.5-standard-deviation geometry unions, and the $|\varphi|\le15^\circ$ moment union. In R1 and R2, even/odd PLs are recomputed under exact whitening $\bm{\Sigma}_k$ and scalar whitening $\lambda_{\max}\mathbf{I}$.

\begin{table}[!t]
\centering
\caption{Simulated Scenarios}
\label{tab:scenarios}
\tablefont
\begin{tabular}{@{}>{\raggedright\arraybackslash}p{0.22\linewidth}>{\raggedright\arraybackslash}p{0.72\linewidth}@{}}
\toprule
ID & Model perturbation \\
\midrule
\multicolumn{2}{@{}l}{\textit{Reference and SNR scaling}} \\
M0 & none (1370-run paired reference) \\
P6--P20 & SNR raised by 6, 10, and 20~dB at every station \\
\addlinespace
\multicolumn{2}{@{}l}{\textit{Model-mismatch scenarios}} \\
C1--C5 & seawater conductivity $\pm10\%$ (C1, C2), sediment (C3) or deeper-layer (C4, C5) resistivity $\times0.5$ or $\times2$ \\
L1--L6 & sediment thickness (L1, L2), and top (L3, L4) and thickness (L5, L6) of the 300-$\Omega\cdot$m layer \\
G0--G2 & station positions, 20, 50, and 100~m RMS per axis \\
G3, G4 & electrode azimuths $5^\circ$ RMS (G3) and channel gains 5\% RMS (G4) \\
S0--S6 & complex gain common to all channels (S0), per station (S1--S5), per channel (S6) \\
A1, A2 & dipole moment offset from the velocity by $\pm5^\circ$ and $\pm15^\circ$ \\
N1--N6 & noise std. dev. $\times1.25$--$\times2$ (N1--N3), log-uniform $[0.5,2]$ channels (N4), AR(1) (N5), Student-$t$ (N6) \\
R1, R2 & 50\% noise power from 2-D horizontal background field, uniform (R1) or 5-km correlated (R2) \\
X1 & seawater conductivity $-5\%$, station positions 50~m and azimuths $3^\circ$ RMS, gains 3\% RMS, noise std. dev. $\times1.2$ \\
\addlinespace
\multicolumn{2}{@{}l}{\textit{Robust PLs on identical observations}} \\
M0, G1--G3, X1 & guarded block split and geometry-robust union over $\Delta$ \\
M0, A1, A2 & guarded block split and moment union over $|\varphi|\le15^\circ$ \\
N5, R1, R2 & guarded block split (N5), and declared or $\lambda_{\max}\mathbf{I}$ whitening (R1, R2) \\
\bottomrule
\end{tabular}
\end{table}

\section{Results}
\label{sec:results}

\subsection{Nominal Integrity: Zero False Confidence}
\label{sec:nominal}

\begin{figure*}[!t]
\centering
\includegraphics[width=\widefigwidth]{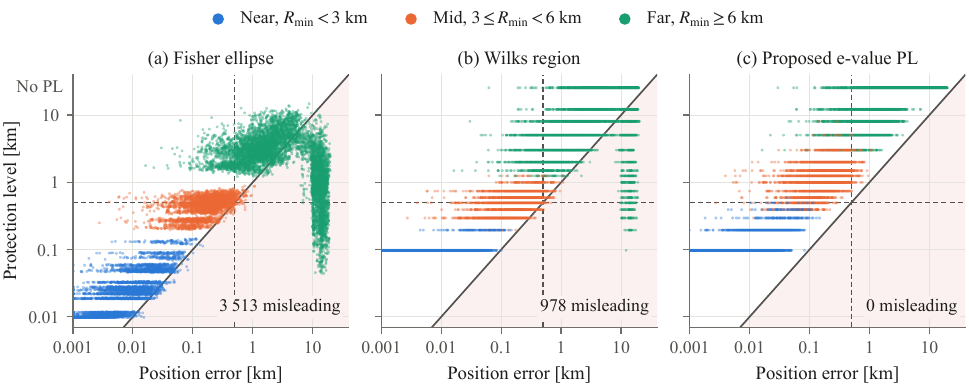}
\caption{Protection level against position error for (a) the Fisher-ellipse PL, (b) the Wilks PL, and (c) the proposed PL on the same 14\,500 estimates.}
\label{fig:stanford}
\end{figure*}

Under the nominal model, the proposed PL produces zero misleading outputs across all 14\,500 runs (Table~\ref{tab:nominal}). On the exact same VP estimates, raw errors exceed 500~m in 44.3\% of runs. Conventional bounds fail frequently: 24.2\% for Fisher ellipses and 6.7\% for Wilks regions. At $\alpha=0.05$, the cross-fit set covers $\xi^{*}$ in 99.91\% of runs, exceeding $1-\alpha$ due to the split-sample margin of Section~\ref{sec:cost}. The remaining 0.09\% of runs either report $\PL=\infty$ or still satisfy $\lVert\hat{\mathbf{z}}-\mathbf{r}_0\rVert\le\PL$.

\begin{table}[!t]
\centering
\caption{Integrity and Availability in the Nominal Study (14\,500 Runs). Bracketed Ranges Are Wilson 95\% Confidence Intervals}
\label{tab:nominal}
\tablefont
\setlength{\tabcolsep}{3pt}
\begin{tabular}{@{}lcccc@{}}
\toprule
Method & \makecell{Integrity\\risk} & \makecell{HMI,\\0.5~km} & \makecell{Avail.,\\0.5~km} & \makecell{Avail.,\\1~km} \\
\midrule
Proposed, $\alpha=0.05$ & 0 [0\%, 0.03\%] & 0 & 33.2\% & 41.8\% \\
Proposed, $\alpha=0.01$ & 0 [0\%, 0.03\%] & 0 & 32.4\% & 39.6\% \\
Wilks region & 6.7\% [6.4\%, 7.2\%] & 0.77\% & 44.8\% & 53.8\% \\
Fisher ellipse & 24.2\% [23.5\%, 24.9\%] & 5.7\% & 50.0\% & 63.7\% \\
VP without PL & -- & 44.3\% & 100\% & 100\% \\
\bottomrule
\end{tabular}
\end{table}

The error--PL scatter plot explains these long-range failures (Fig.~\ref{fig:stanford}). Misleading outputs fall below the diagonal, dashed lines mark $\AL=0.5$~km, and unavailable reports sit at the top. Beyond 6~km, VP estimates frequently converge to competing lobes more than 10~km away. Local curvature still keeps Fisher ellipses small, and multimodal likelihoods break the $\chi^{2}$ calibration of Wilks regions. In contrast, every proposed PL stays above the diagonal, automatically withholding ambiguous far-band runs.

Stratifying by distance band exposes a sharp operational transition (Table~\ref{tab:bands}). Within 3~km of a station, the proposed PL reaches 100\% availability at both alert limits without sacrificing integrity. Availability declines in the mid band (10.2\% at 0.5~km and 50.6\% at 1~km) and drops to 0\% beyond 6~km. Beyond 9~km, Fisher ellipses fail in 78.9\% of runs and Wilks regions in 23.0\%. Physical array limits and the split-sample margin behind this mid- and far-band drop are separated next.

\begin{table}[!t]
\centering
\caption{Results by Distance Band in the Nominal Study ($\alpha=0.05$). Signal Energy $\gamma_A$ and Decorrelation $1-|\rho_{AB}|^{2}$ Are State Medians for the Worst-Case $\AL=1$~km Competitor $B$}
\label{tab:bands}
\tablefont
\setlength{\tabcolsep}{3pt}
\begin{tabular}{@{}lcccc@{}}
\toprule
$R_{\min}$ band & $<3$~km & 3--6~km & 6--9~km & $\ge9$~km \\
\midrule
States & 39 & 29 & 23 & 24 \\
Runs & 4500 & 3100 & 2900 & 4000 \\
VP median error & 8~m & 170~m & 1091~m & 12.1~km \\
VP error $>500$~m & 0 & 2.5\% & 81.7\% & 99.6\% \\
\addlinespace
Median $\gamma_A$ & 46.0~dB & 26.0~dB & 14.3~dB & 5.1~dB \\
Median $1-|\rho_{AB}|^{2}$ & 0.106 & 0.091 & 0.050 & 0.026 \\
\addlinespace
Ceiling, 0.5~km & 100\% & 100\% & 19.3\% & 10.6\% \\
Ceiling, 1~km & 100\% & 100\% & 47.8\% & 13.5\% \\
\addlinespace
Proposed avail., 0.5~km & 100\% & 10.2\% & 0 & 0 \\
Proposed avail., 1~km & 100\% & 50.6\% & 0 & 0 \\
Proposed integrity risk & 0 & 0 & 0 & 0 \\
\addlinespace
Wilks avail., 0.5~km & 100\% & 60.7\% & 0 & 2.7\% \\
Wilks avail., 1~km & 100\% & 99.4\% & 0.2\% & 5.4\% \\
Wilks integrity risk & 0 & 0.97\% & 0.93\% & 23.0\% \\
Wilks HMI, 0.5~km & 0 & 0.16\% & 0 & 2.7\% \\
Fisher integrity risk & 2.0\% & 2.3\% & 6.7\% & 78.9\% \\
Fisher HMI, 0.5~km & 0 & 0.29\% & 0.03\% & 20.4\% \\
\bottomrule
\end{tabular}
\end{table}

\subsection{Physical Limits and Split-Sample Cost}
\label{sec:ceiling}
\label{sec:blindzone-results}

\begin{figure*}[!t]
\centering
\includegraphics[width=0.72\widefigwidth]{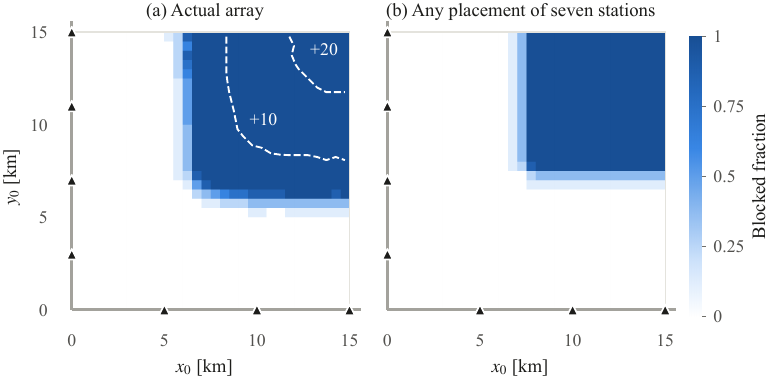}
\caption{Fraction of blocked track directions for (a) the actual array and (b) any placement of seven stations on the arms. Dashed white contours in (a) mark the 0.5 blocked-fraction boundary at $+10$ and $+20$~dB source power. Black triangles mark actual station positions for reference.}
\label{fig:blindzone}
\end{figure*}

\textit{Blind zone of the L-shaped array.} Bound \eqref{eq:blindzone} confirms an intrinsic geometric blind zone rather than poor sensor spacing (Fig.~\ref{fig:blindzone}). At nominal SNR, 35.5\% of grid states are blocked on the actual array, starting near 7~km from both arms. Bound \eqref{eq:blindzone} leaves at least 26.6\% blocked for any seven-station placement along those arms. Adding stations moves this boundary slowly (at least 17.2\% stay blocked with 30 stations). In contrast, raising SNR by 10 and 20~dB shrinks actual-array blocking to 18.9\% and 4.1\% (dashed contours in Fig.~\ref{fig:blindzone}(a)).

\begin{figure*}[!t]
\centering
\includegraphics[width=\widefigwidth]{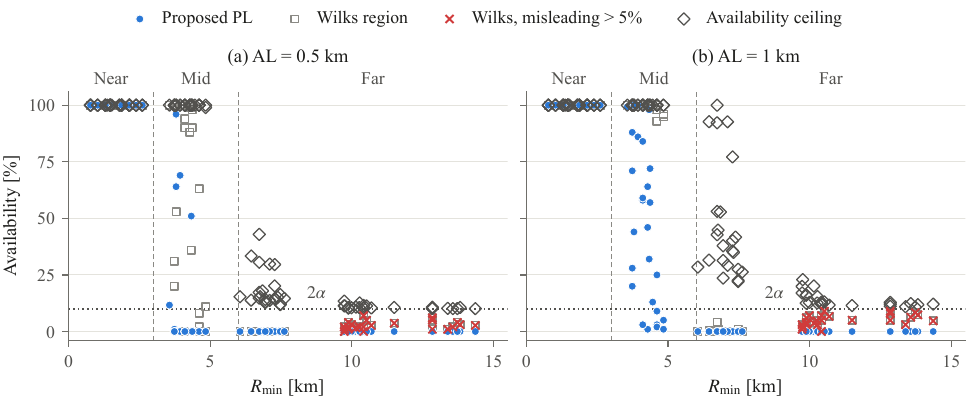}
\caption{Availability of the proposed PL and the Wilks region for each state against $R_{\min}$, with the availability ceiling, at (a) $\AL=0.5$~km and (b) $\AL=1$~km.}
\label{fig:ceiling}
\end{figure*}

\textit{Attenuation-driven availability ceiling.} At all 115 states, empirical availability stays at or below the ceiling from \eqref{eq:converse} and \eqref{eq:mixture} (Fig.~\ref{fig:ceiling}, Table~\ref{tab:bands}). Zero availability beyond 6~km therefore reflects physical attenuation rather than method conservatism. Beyond 9~km, the minimum separation drops to 0.003--0.09~nat. The ceiling then collapses to 10.6\% ($\AL=0.5$~km) and 13.5\% ($\AL=1$~km), near the $2\alpha=10\%$ floor. Between 6 and 9~km, multicompetitor mixtures tighten the $\AL=1$~km ceiling from 59.0\% (single competitors) to 47.8\%. Factorization \eqref{eq:U-factor} identifies the dominant cause. From the near band to ranges beyond 9~km, median signal energy $\gamma_A$ decreases by 41~dB. Median decorrelation $1-|\rho_{AB}|^{2}$ declines only from 0.106 to 0.026. Scaling $\gamma_A$ in \eqref{eq:U-factor} thus lifts the $\AL=1$~km two-point ceiling to 100\% at 6--9~km (+10~dB) and 87.4\% beyond 9~km (+20~dB).

\textit{Split-sample cost and SNR scaling.} In contrast to the physics-limited far band, mid-band availability falls below the Wilks region (50.6\% versus 99.4\% at $\AL=1$~km). This gap matches the 6.7-dB split-sample cost of Section~\ref{sec:cost}. Across nominal mid-band runs, the median PL ratio to the paired Wilks PL is 2.0, with quartiles of 1.9 and 2.5. This value matches the analytic ratio 2.2. In the near band, both PLs sit at the 0.1-km grid floor.

The paired SNR sweep (M0 and P6--P20) confirms this margin directly. This paired design uses different per-state draw counts, weighting near and mid states more heavily than far states (Appendix~\ref{app:search}). Consequently, M0 differs from Tables~\ref{tab:nominal} and \ref{tab:bands} in both overall (61.5\% versus 41.8\%) and mid-band (47.0\% versus 50.6\%) $\AL=1$~km availability. Across the elevated-SNR scenarios (P6--P20), Fisher ellipses and Wilks regions still yield 35--73 and 2--12 misleading outputs per scenario. In contrast, the proposed PL produces zero across M0 and P6--P20. Across 0, 6, 10, and 20~dB, overall $\AL=1$~km availability reaches 61.5\%, 79.1\%, 80.1\%, and 89.6\%. Specifically, a 6-dB gain eliminates the mid-band split-sample penalty, lifting mid-band availability from 47.0\% to 99.1\%. Simultaneously, the median mid-band PL drops from 1.25~km to 0.6~km. Its median ratio to the nominal Wilks PL is then 1.0, close to the predicted 1.1. Between 6 and 9~km, availability reaches 7.2\% at +10~dB and 97.8\% at +20~dB. Beyond 9~km, it reaches 3.5\% at +20~dB against a ceiling of 87.4\%. Combining the 6.7-dB split-sample cost with multilobe ambiguity beyond 6~km therefore demands roughly 10~dB more SNR than two-point bounds predict. Abundant signal energy thus secures 100\% nominal availability within 3~km, shifting the critical risk to near-array model mismatches.

\subsection{Silent Near-Array Breakdown Under Model Mismatch}
\label{sec:mismatch}

Across the 30 mismatch scenarios in Table~\ref{tab:mismatch}, integrity holds under small or coefficient-absorbed perturbations but breaks silently near the array under state-shift errors. Seawater conductivity shifts, seabed resistivity changes, 20-m station offsets, common gains, and pure station phases cause zero misleading outputs out of 1370 runs. Noise underestimation up to 6~dB, unequal channel noise, heavy-tailed noise, and 5\% channel-gain errors cause at most two. By contrast, station offsets (G1--G2), azimuth errors (G3), 1-dB station gains (S1, S3), and a 200-m sediment layer (L2) break integrity frequently. They cause 34--251 near-band misleading outputs (5.4\%--40.2\% of 624). Near-band GOF alarm rates stay low for G1--G3, S1, and S3 (0.3\%--9.8\%, Appendix~\ref{app:mismatch}) and reach 26.6\% for L2. Across all 1370 runs, their overall GOF alarm rates are only 0.1\%--12.1\%. Larger station gains (S5), channel gains (S6), and combined errors (X1) also cause 131--147 near-band misleading outputs. Unlike the silent cases above, their large residuals trigger frequent near-band GOF alarms (34.6\%--100\%, or 16.1\%--100\% overall). In every misleading run, the true state $\xi^{*}$ falls outside $\mathcal{C}(\mathbf{y})$, confirming search fidelity. All misleading outputs from response errors occur below 6~km. This short-range concentration confirms the near-array SNR paradox of Section~\ref{sec:mismatch-theory}. Separately, AR(1) temporal correlation (N5) breaks subset independence rather than template accuracy, causing 26 misleading outputs.

\begin{table*}[!t]
\centering
\caption{Integrity Under Model Mismatch (1370 Runs per Scenario, $\alpha=0.05$)}
\label{tab:mismatch}
\tablefont
\setlength{\tabcolsep}{4pt}
\begin{tabular}{@{}llcccccc@{}}
\toprule
ID & Model perturbation & \makecell{Misleading,\\all (of 1370)} & \makecell{Misleading,\\near (of 624)} & Coverage & \makecell{GOF\\alarm} & \makecell{Wilks\\risk} & \makecell{Fisher\\risk} \\
\midrule
M0 & none (paired reference) & 0 & 0 & 100\% & 0.1\% & 2.6\% & 9.6\% \\
\addlinespace
\multicolumn{8}{@{}l}{\textit{Seawater and seabed medium}} \\
C1 & seawater conductivity $-10\%$ & 0 & 0 & 81.8\% & 2.2\% & 1.9\% & 26.4\% \\
C2 & seawater conductivity $+10\%$ & 0 & 0 & 84.9\% & 0.8\% & 2.6\% & 25.5\% \\
C3 & sediment resistivity $\times2$ & 0 & 0 & 85.3\% & 5.3\% & 2.0\% & 23.1\% \\
C4 & deeper-layer resistivities $\times0.5$ & 0 & 0 & 89.4\% & 11.7\% & 2.8\% & 21.8\% \\
C5 & deeper-layer resistivities $\times2$ & 0 & 0 & 94.9\% & 5.4\% & 2.3\% & 15.0\% \\
L1 & sediment 50~m thick & 0 & 0 & 84.7\% & 6.7\% & 1.9\% & 24.5\% \\
L2 & sediment 200~m thick & 49 & 49 & 76.6\% & 12.1\% & 6.5\% & 34.3\% \\
L3 & 300-$\Omega\cdot$m layer top at 300~m & 0 & 0 & 89.7\% & 5.8\% & 2.4\% & 19.4\% \\
L4 & 300-$\Omega\cdot$m layer top at 1200~m & 6 & 6 & 82.0\% & 21.8\% & 3.7\% & 32.3\% \\
L5 & 300-$\Omega\cdot$m layer 1000~m thick & 0 & 0 & 100\% & 0.1\% & 2.7\% & 10.0\% \\
L6 & 300-$\Omega\cdot$m layer 4000~m thick & 0 & 0 & 100\% & 0.1\% & 2.6\% & 10.4\% \\
\addlinespace
\multicolumn{8}{@{}l}{\textit{Station geometry and channel gains}} \\
G0 & station positions, 20~m RMS & 0 & 0 & 69.6\% & 0.1\% & 2.6\% & 31.9\% \\
G1 & station positions, 50~m RMS & 48 & 48 & 59.9\% & 0.1\% & 7.0\% & 45.0\% \\
G2 & station positions, 100~m RMS & 251 & 251 & 54.2\% & 0.8\% & 26.2\% & 53.3\% \\
G3 & electrode azimuths, $5^\circ$ RMS & 163 & 163 & 55.6\% & 2.1\% & 19.7\% & 50.7\% \\
G4 & channel gains, 5\% RMS & 2 & 2 & 69.3\% & 17.7\% & 2.9\% & 35.8\% \\
S0 & common gain, 1~dB and $5^\circ$ RMS & 0 & 0 & 100\% & 0.1\% & 2.2\% & 10.2\% \\
S1 & station gains, 1~dB RMS & 36 & 34 & 81.5\% & 0.9\% & 9.5\% & 34.3\% \\
S2 & station phases, $5^\circ$ RMS & 0 & 0 & 99.9\% & 3.9\% & 2.7\% & 10.1\% \\
S3 & station gains, 1~dB and $5^\circ$ RMS & 37 & 34 & 82.3\% & 4.5\% & 9.3\% & 33.4\% \\
S4 & station gains, 0.5~dB and $2.5^\circ$ RMS & 0 & 0 & 91.8\% & 0.7\% & 3.1\% & 19.9\% \\
S5 & station gains, 2~dB and $10^\circ$ RMS & 161 & 142 & 67.6\% & 16.1\% & 26.6\% & 51.1\% \\
S6 & channel gains, 1~dB and $5^\circ$ RMS & 147 & 147 & 56.6\% & 38.8\% & 18.5\% & 51.9\% \\
\addlinespace
\multicolumn{8}{@{}l}{\textit{Noise statistics and combined mismatch}} \\
N1 & noise std. dev. $\times1.25$ & 1 & 1 & 99.5\% & 100\% & 5.8\% & 16.4\% \\
N2 & noise std. dev. $\times1.5$ & 0 & 0 & 98.8\% & 100\% & 11.5\% & 24.8\% \\
N3 & noise std. dev. $\times2$ & 2 & 0 & 96.8\% & 100\% & 22.3\% & 43.9\% \\
N4 & log-uniform $[0.5,2]$ channel std. dev. & 0 & 0 & 99.8\% & 0.6\% & 4.9\% & 11.5\% \\
N5 & AR(1) windows, $\rho=0.5$ (var. $\sigma_0^{2}$) & 26 & 1 & 76.9\% & 0.5\% & 14.1\% & 31.5\% \\
N6 & Student-$t$, $\nu=3$ (var. $\sigma_0^{2}$) & 0 & 0 & 100\% & 16.1\% & 6.0\% & 12.2\% \\
X1 & combined (Table~\ref{tab:scenarios}) & 131 & 131 & 55.3\% & 100\% & 19.6\% & 55.5\% \\
\bottomrule
\end{tabular}
\end{table*}

\begin{figure*}[!t]
\centering
\includegraphics[width=\widefigwidth]{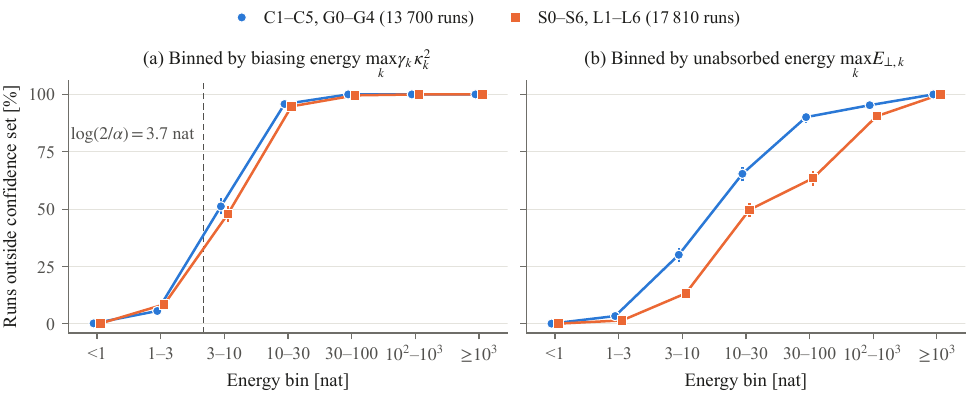}
\caption{Noncoverage rate against (a) maximum half-record biasing energy $\max_{k=1,2}\gamma_k\kappa_k^{2}$ and (b) maximum half-record unabsorbed energy $\max_{k=1,2}E_{\perp,k}$ across both mismatch groups ($\alpha=0.05$). The dashed line in (a) marks the onset scale $\log(2/\alpha)=3.7$~nat.}
\label{fig:dose}
\end{figure*}

Empirical failure curves confirm the first-order biasing law \eqref{eq:loge-rise} (Fig.~\ref{fig:dose}, Appendix~\ref{app:mismatch}). Binned by maximum half-record biasing energy $\max_{k=1,2}\gamma_k\kappa_k^{2}$, both distinct mismatch groups collapse onto one curve (Fig.~\ref{fig:dose}(a)). These two groups separate medium/geometry errors (C1--C5, G0--G4) from gain/layer errors (S0--S6, L1--L6). Coverage loss begins near the onset line at $\log(2/\alpha)=3.7$~nat. In the 3--10-nat bin around the predicted 7.0-nat midpoint, roughly half of the runs lose coverage. Binned instead by total unabsorbed energy $\max_{k=1,2}E_{\perp,k}$, the two groups separate due to nonbiasing residual energy (Fig.~\ref{fig:dose}(b)). Residual GOF tests miss both state-shift bias and temporal correlation. Restoring integrity therefore requires the targeted defenses of Section~\ref{sec:robust}, evaluated next.

\subsection{Restoring Guarantees and the Availability Trade-Off}
\label{sec:robust-results}
\label{sec:source}

\begin{figure*}[!t]
\centering
\includegraphics[width=\widefigwidth]{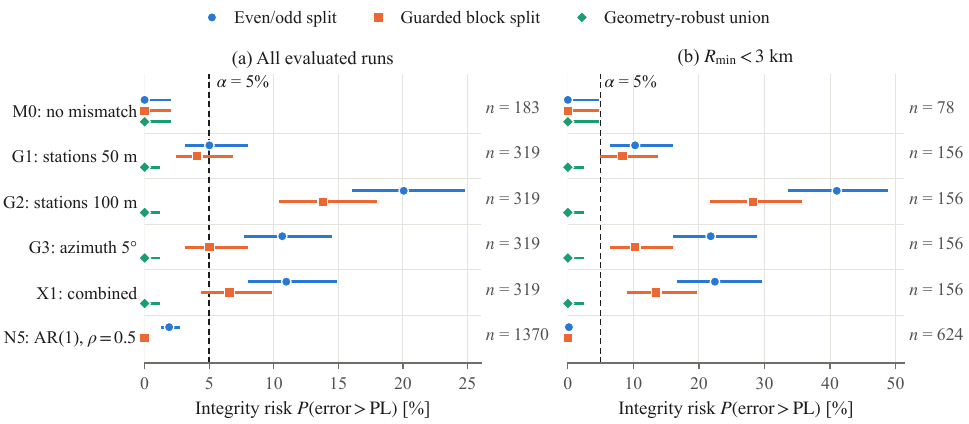}
\caption{Integrity risk on identical observations for (a) all evaluated cases (union subsets for M0, G1--G3, and X1, plus all 1370 N5 runs) and (b) the near band.}
\label{fig:robust}
\end{figure*}

\textit{Station geometry.} Robust unions are tested on stratified paired subsets of 319 runs per mismatch case and 183 in M0 (Appendix~\ref{app:search}). Declared 3.5-standard-deviation tolerance unions \eqref{eq:union} cover 99.1\%--99.4\% of true geometries. They eliminate every misleading output in G1--G3 and X1 and keep M0 at zero misleading outputs (Table~\ref{tab:robust}, Fig.~\ref{fig:robust}). In X1, $\Delta$ covers only station position and azimuth errors. Achieving zero misleading outputs despite unmodeled conductivity, gain, and noise errors demonstrates empirical margin beyond \eqref{eq:robust-coverage}. In contrast, the guarded block split alone cuts geometry failures only partially. Survey offsets act through state shifts rather than temporal correlation.

\begin{table*}[!t]
\centering
\caption{Misleading Outputs of Three PL Constructions on Identical Runs ($\alpha=0.05$). The Union Column Lists the Count and Wilson 95\% Confidence Interval}
\label{tab:robust}
\tablefont
\begin{tabular}{@{}llrcccc@{}}
\toprule
Scenario & Tolerance class & Runs & \makecell{Even/odd\\split} & \makecell{Block\\split} & Union & \makecell{True geometry\\in class} \\
\midrule
M0 & each of the four & 183 & 0 & 0 & 0 (0\%, [0\%, 2.1\%]) & 100\% \\
G1 & $R_p=175$~m & 319 & 16 & 13 & 0 (0\%, [0\%, 1.2\%]) & 99.1\% \\
G2 & $R_p=350$~m & 319 & 64 & 44 & 0 (0\%, [0\%, 1.2\%]) & 99.1\% \\
G3 & $R_a=17.5^\circ$ & 319 & 34 & 16 & 0 (0\%, [0\%, 1.2\%]) & 99.4\% \\
X1 & $R_p=175$~m, $R_a=10.5^\circ$ & 319 & 35 & 21 & 0 (0\%, [0\%, 1.2\%]) & 99.1\% \\
\bottomrule
\end{tabular}
\end{table*}

\begin{figure*}[!t]
\centering
\includegraphics[width=\widefigwidth]{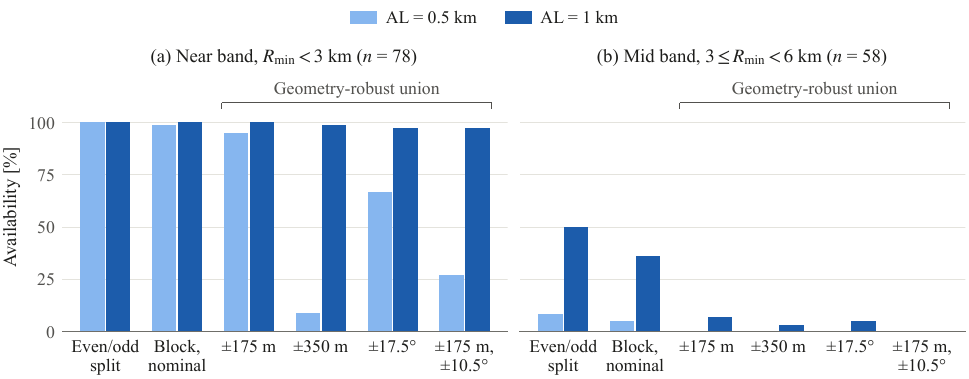}
\caption{Availability without mismatch (M0) of the even/odd split, the block split, and the geometry-robust union for (a) the near band and (b) the mid band.}
\label{fig:tradeoff}
\end{figure*}

This protection carries a direct availability cost (Fig.~\ref{fig:tradeoff}). Across the four tolerance classes on M0, near-band median PLs widen from 0.1~km to 0.4--0.75~km. At $\AL=1$~km, near-band availability stays at or above 97.4\%. At $\AL=0.5$~km, however, near-band availability is 94.9\% for $R_p=175$~m (50~m RMS) and 66.7\% for $R_a=17.5^\circ$ ($5^\circ$ RMS). It falls further to 26.9\% (combined $R_p=175$~m, $R_a=10.5^\circ$) and 9.0\% for $R_p=350$~m (100~m RMS). Across all 464 M0 mid-band runs, half-track block splitting lowers $\AL=1$~km availability from 47.0\% to 33.0\%. On the 58-run subset in Fig.~\ref{fig:tradeoff}(b), it drops from 50.0\% to 36.2\%, and geometry tolerances cut it to 0\%--6.9\%. Survey precision thus directly sets the finest usable near-array alert limit.

\textit{Dipole misalignment.} Moment misalignment likewise acts as a silent state shift. Under the even/odd split at $\pm5^\circ$ (A1, 1370 runs), coverage drops to 51.5\% with 18 misleading outputs. None of these misleading outputs triggers a GOF alarm. At $\pm15^\circ$ (A2, 1370 runs), 333 outputs are misleading across 31 of the 115 states. Across 2270 runs in A1 and A2 (1135 each, using one far-band draw per state), the $|\varphi|\le15^\circ$ block union restores 100\% coverage with zero misleading outputs. On this near/mid-weighted 1135-run subset, block-split $\AL=1$~km availability is 68.5\% on M0, 67.9\% on A1, and 61.6\% on A2. The moment union reaches 66.4\% (A1) and 58.3\% (A2). On the 183-run M0 subset (54.1\% block-split baseline), this union costs just 1.1 percentage points of availability relative to the block split.

\textit{Correlated noise.} Both noise defenses of Section~\ref{sec:robust} handle correlated noise effectively (Table~\ref{tab:corr-noise}). Under AR(1) correlation (N5, Fig.~\ref{fig:robust}(a)), the guarded block split suppresses cross-subset correlation from $\rho=0.5$ to $\rho^{3}=0.125$. It eliminates all 26 misleading outputs, lifts coverage from 76.9\% to 98.7\%, and lowers $\AL=1$~km availability from 68.3\% (inflated by temporal correlation) to 49.9\%. Under spatially correlated background noise (R1, R2), nominal even/odd PLs already yield zero misleading outputs with at least 99.6\% coverage. Scalar dominating whitening ($\lambda_{\max}\mathbf{I}$) satisfies \eqref{eq:dominating} at a moderate availability cost. It lowers $\AL=1$~km availability from 61.5\% to 49.1\% in R1 and from 60.1\% to 53.9\% in R2. With known $\bm{\Sigma}_k$, exact whitening preserves zero misleading outputs (100\% coverage in R1 and 99.9\% in R2). Moreover, canceling the rank-2 uniform field in R1 halves the noise variance across the 19 orthogonal modes. In R1, exact whitening thus raises availability to 72.6\% overall (from 47.0\% to 79.7\% in the mid band). In R2, availability stays nearly unchanged at 59.9\%.

\begin{table}[!t]
\centering
\caption{Integrity and Availability Under Correlated Noise (1370 Runs per Scenario, $\alpha=0.05$)}
\label{tab:corr-noise}
\tablefont
\setlength{\tabcolsep}{3.5pt}
\begin{tabular}{@{}llccc@{}}
\toprule
ID & PL construction & Misleading & Coverage & \makecell{Avail.,\\1~km} \\
\midrule
N5 & even/odd split & 26 & 76.9\% & 68.3\% \\
N5 & guarded block split & 0 & 98.7\% & 49.9\% \\
\addlinespace
R1 & even/odd, nominal $\sigma_0^{2}\mathbf{I}$ & 0 & 99.6\% & 61.5\% \\
R1 & even/odd, $\lambda_{\max}\mathbf{I}$ whitened & 0 & 100\% & 49.1\% \\
R1 & even/odd, $\bm{\Sigma}_k$ whitened & 0 & 100\% & 72.6\% \\
\addlinespace
R2 & even/odd, nominal $\sigma_0^{2}\mathbf{I}$ & 0 & 99.9\% & 60.1\% \\
R2 & even/odd, $\lambda_{\max}\mathbf{I}$ whitened & 0 & 100\% & 53.9\% \\
R2 & even/odd, $\bm{\Sigma}_k$ whitened & 0 & 99.9\% & 59.9\% \\
\bottomrule
\end{tabular}
\end{table}

\section{Discussion}
\label{sec:discussion}
\label{sec:implications}

The theoretical bounds and numerical results carry three operational implications for passive seabed electric-field arrays.

\subsection{False Confidence and Target Integrity Risk}

Long-range failures of Fisher ellipses and Wilks regions demonstrate the inadequacy of local and asymptotic bounds under multimodal likelihoods. Enclosing the full unrejected state set is therefore essential to withhold reports affected by distant ambiguous peaks. Crucially, tightening the risk target carries little availability penalty. By \eqref{eq:cost}, the required signal separation grows only logarithmically as $\log(1/\alpha)$. Lowering $\alpha$ fivefold from 0.05 to 0.01 reduces nominal $\AL=1$~km availability by just 2.2 percentage points, from 41.8\% to 39.6\% (Table~\ref{tab:nominal}).

\subsection{Near-Array Calibration Budget}

High near-array SNR removes noise limits but cannot protect against uncalibrated geometry, gain, or alignment errors. Residual GOF alarms miss state-shift bias entirely. Operators must therefore build explicit calibration tolerances into $\Delta$ instead of relying on residual checks. Enlarging $\Delta$ restores integrity at the cost of wider near-array PLs under tight alert limits (Fig.~\ref{fig:tradeoff}). Calibration precision thus directly governs the achievable balance between near-array integrity and availability.

\subsection{Engineering Rules for Seabed Array Deployment}

Three practical deployment rules follow for L-shaped seabed electric-field arrays:
\begin{enumerate}
\item \textit{Size the array for the weakest target of interest:} Received signal energy fixes the outer certifiable boundary. Under the nominal benchmark, steep attenuation dominates beyond 7--8~km from both arms (Fig.~\ref{fig:blindzone}). Any station layout along those arms faces this same outer limit. Expanding the certifiable region therefore requires stronger target signatures or closer stations rather than denser spacing along the same arms.
\item \textit{Match calibration precision to the target alert limit:} Supporting $\AL=0.5$~km near the array requires station-survey errors near or below 50~m RMS. Wider 100-m RMS tolerances make this alert limit largely unusable (Fig.~\ref{fig:tradeoff}(a)). Under $5^\circ$ RMS azimuth errors ($R_a=17.5^\circ$), near-band availability at $\AL=0.5$~km drops to 66.7\%. Station gains need comparable accuracy: 0.5-dB and $2.5^\circ$ RMS errors cause zero near-band misleading outputs, but 1-dB RMS gain errors produce a 5.4\% misleading rate (Table~\ref{tab:mismatch}).
\item \textit{Calibrate stations in situ with a towed surface source:} Real-time underwater localization with a satellite-positioned extremely low-frequency towed source has been demonstrated \cite{refZhang2023}. A dedicated calibration pass along each arm can reduce station position and azimuth errors well below the 50-m and $5^\circ$ thresholds above. Towed-source navigation and forward-model accuracy then set the remaining tolerance.
\end{enumerate}

\section{Conclusions}
\label{sec:conclusions}

Finite-sample position protection levels have been derived for passive dipole localization using a seabed electric-field array. Observation windows are split into two disjoint subsets, and the unknown dipole coefficient is profiled out. A cross-fit profile-likelihood e-value then defines a global confidence set around the variable-projection estimate, and its enclosing radius sets the protection level. Any unrejected distant peak automatically stretches this radius past the alert limit, withholding the unreliable report. In Monte Carlo simulations, this construction eliminates the long-range false confidence of Fisher ellipses and likelihood-ratio regions, reaching full availability near the array.

Operational performance is governed by contrasting physical boundaries across range. At long range, availability for any valid localizer is bounded by signal energy times waveform decorrelation. Additivity of signal separation across stations creates an intrinsic blind zone far from both arms of an L-shaped array. At intermediate range, data splitting requires a predictable signal-energy margin set solely by the number of fitted parameters and target risk. Near the array, abundant signal energy removes noise limits, shifting vulnerability to model mismatch. Response errors decompose orthogonally into coefficient, state-shift, and residual parts. Station-survey, gain-amplitude, sediment-thickness, and moment-direction errors act through state shifts, silently biasing near-array estimates without triggering residual alarms. Declared-tolerance unions and dominating-covariance whitening restore finite-sample guarantees at a transparent availability cost. A guarded block split further mitigates inter-window correlation.

For seabed deployment, the weakest target sets the outer surveillance boundary, and calibration precision sets the finest near-array alert limit. Future work will estimate dominating covariances from seabed noise, extend tolerances to gains, layers, and maneuvering tracks, and validate towed-source calibration experimentally.

\appendices

\section{Proofs}
\label{app:proofs}

\begin{IEEEproof}[Proof of \eqref{eq:guarantee}]
Write $p_{\boldsymbol{\mu}}$ for the $\CN(\boldsymbol{\mu},\mathbf{I})$ density on subset $W_k$. Conditioned on $\mathbf{y}_{W_{k'}}$, the out-of-sample mean $\boldsymbol{\mu}_k=\hat{c}_{k'}\mathbf{h}_{W_k}(\hat{\xi}_{k'})$ is fixed. Definitions \eqref{eq:profile} and \eqref{eq:Ak} give
\begin{equation}
e^{A_k-C_{W_k}(\xi^{*})}=\frac{p_{\boldsymbol{\mu}_k}(\mathbf{y}_{W_k})}{\sup_{c}p_{c\,\mathbf{h}_{W_k}(\xi^{*})}(\mathbf{y}_{W_k})}\le\frac{p_{\boldsymbol{\mu}_k}(\mathbf{y}_{W_k})}{p_{c^{*}\mathbf{h}_{W_k}(\xi^{*})}(\mathbf{y}_{W_k})} .
\end{equation}
Under the true model, $\mathbf{y}_{W_k}$ has density $p_{c^{*}\mathbf{h}_{W_k}(\xi^{*})}$ independently of $\mathbf{y}_{W_{k'}}$. Consequently, the conditional expectation of the upper bound integrates to $\int p_{\boldsymbol{\mu}_k}(\mathbf{y}_{W_k})\,d\mathbf{y}_{W_k}=1$. Taking expectations over $\mathbf{y}_{W_{k'}}$ and averaging over $k=1,2$ yield $\mathbb{E}[E(\xi^{*})]\le1$, and Markov's inequality gives $P(E(\xi^{*})\ge1/\alpha)\le\alpha$.
\end{IEEEproof}

\begin{IEEEproof}[Proof of \eqref{eq:converse} and \eqref{eq:mixture}]
Define the event $\mathcal{A}=\{\PL\le\AL,\ \lVert\hat{\mathbf{z}}-\mathbf{r}_{0,A}\rVert\le\AL\}$. On $\mathcal{A}$, the triangle inequality gives $\lVert\hat{\mathbf{z}}-\mathbf{r}_{0,B}\rVert\ge\lVert\mathbf{r}_{0,A}-\mathbf{r}_{0,B}\rVert-\AL>\AL\ge\PL$. Event $\mathcal{A}$ is therefore misleading under $B$, so $P_B(\mathcal{A})\le\alpha$ by \eqref{eq:requirement}. Under $A$,
\begin{align}
P_A(\PL\le\AL)&\le P_A(\mathcal{A})+P_A\big(\PL\le\AL<\lVert\hat{\mathbf{z}}-\mathbf{r}_{0,A}\rVert\big)\nonumber\\
&\le P_A(\mathcal{A})+\alpha .
\end{align}
The indicator $\mathbb{I}_{\mathcal{A}}$ thus forms a level-$\alpha$ test of $B$ against $A$. By the Neyman--Pearson lemma, $P_A(\mathcal{A})$ cannot exceed the power of the likelihood-ratio test. With $\mathbf{m}=c_A\mathbf{h}(\xi_A)-c_B\mathbf{h}(\xi_B)$, the log-likelihood ratio $2\,\mathrm{Re}\{\mathbf{m}^{\mathsf{H}}(\mathbf{y}-c_B\mathbf{h}(\xi_B))\}-\lVert\mathbf{m}\rVert^{2}$ follows $\mathcal{N}(-U,2U)$ under $B$ and $\mathcal{N}(U,2U)$ under $A$. Its level-$\alpha$ power is $\Phi(\sqrt{2U}-z_{1-\alpha})$, proving \eqref{eq:converse}. For the equal-weight mixture $\bar{P}_B=\frac{1}{J}\sum_{j=1}^{J}P_{B_j}$, averaging $P_{B_j}(\mathcal{A})\le\alpha$ gives $\bar{P}_B(\mathcal{A})\le\alpha$, so $P_A(\mathcal{A})\le\beta_{\mathrm{mix}}$.
\end{IEEEproof}

\begin{IEEEproof}[Derivation of \eqref{eq:cost-truth} and \eqref{eq:cost}]
Under the nominal model $\mathbf{y}_k=c^{*}\mathbf{h}_k+\mathbf{n}_k$ with out-of-sample prediction $\boldsymbol{\mu}_k=c^{*}\mathbf{h}_k+\bm{\epsilon}_k$, definitions \eqref{eq:profile} and \eqref{eq:Ak} give
\begin{equation}
\log e_k(\xi^{*})=-\frac{|\mathbf{h}_k^{\mathsf{H}}\mathbf{n}_k|^{2}}{\lVert\mathbf{h}_k\rVert^{2}}+2\,\mathrm{Re}\{\bm{\epsilon}_k^{\mathsf{H}}\mathbf{n}_k\}-\lVert\bm{\epsilon}_k\rVert^{2}.
\end{equation}
The first term has mean $-1$, and independence between $\bm{\epsilon}_k$ and $\mathbf{n}_k$ gives zero mean for the second. Let $\mathbf{K}_k$ denote the Jacobian of $c\,\mathbf{h}_{W_k}(\xi)$ with respect to the $p$ real parameters $\bm{\eta}$. First-order expansion gives $\bm{\epsilon}_k=\mathbf{K}_k\Delta\bm{\eta}_{k'}$. The parameter error $\Delta\bm{\eta}_{k'}$ has asymptotic covariance $\mathbf{F}_{k'}^{-1}$, with $\mathbf{F}_{k'}=2\,\mathrm{Re}(\mathbf{K}_{k'}^{\mathsf{H}}\mathbf{K}_{k'})$. Consequently,
\begin{equation}
\mathbb{E}\lVert\bm{\epsilon}_k\rVert^{2}=\tfrac12\,\mathrm{tr}\big\{\mathrm{Re}(\mathbf{K}_k^{\mathsf{H}}\mathbf{K}_k)\,[\mathrm{Re}(\mathbf{K}_{k'}^{\mathsf{H}}\mathbf{K}_{k'})]^{-1}\big\}.
\end{equation}
Interleaved even and odd subsets carry nearly equal Fisher information, making the trace close to $p$ and yielding \eqref{eq:cost-truth}. At any competing state $\xi$, $\log e_k(\xi)=\log e_k(\xi^{*})+C_{W_k}(\xi^{*})-C_{W_k}(\xi)$, and $\mathbb{E}[C_{W_k}(\xi^{*})-C_{W_k}(\xi)]=|c^{*}|^{2}\lVert\mathbf{P}^{\perp}_{\mathbf{h}_{W_k}(\xi)}\mathbf{h}_k\rVert^{2}\approx U(\xi)/2$. Equating the mean log e-values $\mathbb{E}[\log e_1(\xi)]\approx\mathbb{E}[\log e_2(\xi)]$ to $\log(1/\alpha)$ yields \eqref{eq:cost}.
\end{IEEEproof}

\begin{IEEEproof}[Derivation of \eqref{eq:loge-rise}]
Under the real inner product $\mathrm{Re}(\mathbf{x}^{\mathsf{H}}\mathbf{x}')$, orthogonal projection onto the real column span of $\tilde{\mathbf{J}}_k$ is given by
\begin{equation}
\bm{\Pi}_k\mathbf{x}=\tilde{\mathbf{J}}_k\big[\mathrm{Re}(\tilde{\mathbf{J}}_k^{\mathsf{H}}\tilde{\mathbf{J}}_k)\big]^{-1}\mathrm{Re}(\tilde{\mathbf{J}}_k^{\mathsf{H}}\mathbf{x}) ,
\label{eq:Pi}
\end{equation}
so the first-order shift is $\Delta\xi=[\mathrm{Re}(\tilde{\mathbf{J}}_k^{\mathsf{H}}\tilde{\mathbf{J}}_k)]^{-1}\mathrm{Re}(\tilde{\mathbf{J}}_k^{\mathsf{H}}\mathbf{d}_k)$. Write $\mathbf{y}_k=c^{*}(\mathbf{h}_k+\mathbf{d}_k)+\mathbf{n}_k$ on subset $W_k$, and let $\boldsymbol{\mu}_k$ denote the out-of-sample prediction in \eqref{eq:Ak}. Equations \eqref{eq:profile} and \eqref{eq:Ak} give
\begin{equation}
\log e_k=\lVert\mathbf{P}^{\perp}_k\mathbf{y}_k\rVert^{2}-\lVert\mathbf{y}_k-\boldsymbol{\mu}_k\rVert^{2} .
\end{equation}
Under the assumption of Section~\ref{sec:mismatch-theory}, the fit on $W_{k'}$ absorbs the first two parts of \eqref{eq:split}. To first order, $\boldsymbol{\mu}_k=c^{*}\mathbf{h}_k+c^{*}(\mathbf{d}_k-\mathbf{d}^{\mathrm{res}}_k)+\bm{\epsilon}_k$, with zero-mean prediction error $\bm{\epsilon}_k$ from $W_{k'}$. Substituting $\mathbf{y}_k-\boldsymbol{\mu}_k=c^{*}\mathbf{d}^{\mathrm{res}}_k+\mathbf{n}_k-\bm{\epsilon}_k$ and $\mathbf{P}^{\perp}_k\mathbf{y}_k=c^{*}\mathbf{P}^{\perp}_k\mathbf{d}_k+\mathbf{P}^{\perp}_k\mathbf{n}_k$ yields
\begin{multline}
\log e_k=\log e^{0}_k+|c^{*}|^{2}\big(\lVert\mathbf{P}^{\perp}_k\mathbf{d}_k\rVert^{2}-\lVert\mathbf{d}^{\mathrm{res}}_k\rVert^{2}\big)\\
+2\,\mathrm{Re}\big\{(c^{*}\bm{\Pi}_k\mathbf{d}_k)^{\mathsf{H}}\mathbf{n}_k+(c^{*}\mathbf{d}^{\mathrm{res}}_k)^{\mathsf{H}}\bm{\epsilon}_k\big\},
\end{multline}
with nominal value $\log e^{0}_k=\lVert\mathbf{P}^{\perp}_k\mathbf{n}_k\rVert^{2}-\lVert\mathbf{n}_k-\bm{\epsilon}_k\rVert^{2}$. Orthogonality in \eqref{eq:split} gives $\lVert\mathbf{P}^{\perp}_k\mathbf{d}_k\rVert^{2}-\lVert\mathbf{d}^{\mathrm{res}}_k\rVert^{2}=\lVert\bm{\Pi}_k\mathbf{d}_k\rVert^{2}$, and zero-mean noise eliminates the cross terms in expectation.
\end{IEEEproof}

\begin{IEEEproof}[Proof of \eqref{eq:robust-coverage}]
Under $\delta^{*}\in\Delta$ and $\xi^{*}\notin\mathcal{C}_{\mathrm{rob}}(\mathbf{y})$, definition \eqref{eq:union} implies $E(\xi^{*};\delta^{*})\ge\min_{\delta\in\Delta}E(\xi^{*};\delta)\ge1/\alpha$. Here $E(\cdot;\delta^{*})$ evaluates exact true-geometry templates in the denominators of \eqref{eq:evalue}, with numerator fits fixed on the opposite subset. By \eqref{eq:guarantee}, this event has probability at most $\alpha$. Adding $P(\delta^{*}\notin\Delta)$ yields \eqref{eq:robust-coverage}.
\end{IEEEproof}

\begin{IEEEproof}[Proof of the guarantee under \eqref{eq:dominating}]
Whitening subset $W_k$ by $\bm{\Sigma}'_k$ transforms its noise $\mathbf{n}_k$ to covariance $\mathbf{B}_k=\bm{\Sigma}'^{-1/2}_k\bm{\Sigma}_k\bm{\Sigma}'^{-1/2}_k\preceq\mathbf{I}$. Write $p_{\boldsymbol{\mu}}$ for the working $\CN(\boldsymbol{\mu},\mathbf{I})$ density evaluated on the $\bm{\Sigma}'^{-1/2}_k$-whitened vectors. Following the proof of \eqref{eq:guarantee}, the $k$th likelihood-ratio term at $\xi^{*}$ is bounded by
\begin{equation}
\frac{p_{\boldsymbol{\mu}_k}(\mathbf{y}_{W_k})}{p_{c^{*}\mathbf{h}_{W_k}(\xi^{*})}(\mathbf{y}_{W_k})}=\exp\!\big(2\,\mathrm{Re}\{\mathbf{m}_k^{\mathsf{H}}\mathbf{n}_k\}-\lVert\mathbf{m}_k\rVert^{2}\big),
\end{equation}
with $\mathbf{m}_k=\boldsymbol{\mu}_k-c^{*}\mathbf{h}_{W_k}(\xi^{*})$ fixed given $W_{k'}$. The term $2\,\mathrm{Re}\{\mathbf{m}_k^{\mathsf{H}}\mathbf{n}_k\}$ follows $\mathcal{N}(0,2\mathbf{m}_k^{\mathsf{H}}\mathbf{B}_k\mathbf{m}_k)$. The conditional expectation of this upper bound is therefore $\exp\{-\mathbf{m}_k^{\mathsf{H}}(\mathbf{I}-\mathbf{B}_k)\mathbf{m}_k\}\le1$. Averaging over $k$ completes the proof.
\end{IEEEproof}

\section{Computation, Sampling Protocol, and Verification}
\label{app:search}

\subsection{Point Estimation and Sampling Protocol}
Point estimation by VP starts from a 43\,200-state dictionary on a 0.5-km grid. It spans 24 headings and two speeds (2.31 and 2.83~m/s, or 4.5 and 5.5~kn). Eight top-scoring states at least 0.75~km apart and their time reversals are refined by trust-region least squares within 600 evaluations. Here time reversal swaps track start and end positions and reverses heading to $\theta+\pi$. Nominal runs cover 15 targeted tracks (300 runs each) and 100 grid states ($\{1,4,7,10,13\}$~km start coordinates, headings $\{45^\circ,135^\circ,225^\circ,315^\circ\}$, 2.57~m/s, 100 runs each). The 7200-state blind-zone grid uses 0.5-km spacing and eight headings at 2.57~m/s. Optimizing $c_B$ only reduces $U$, so any blocked equal-coefficient pair remains blocked under \eqref{eq:U-factor}. Availability ceilings take the smallest bound over single competitors, pairwise mixtures, and uniform mixtures on the $2\,\AL$ circle and distant dictionary lobes. Mixture power $\beta_{\mathrm{mix}}$ is evaluated using $2\times10^{5}$ Monte Carlo draws in the $(J+1)$-dimensional mean subspace.

Each 1370-run paired scenario uses 16 draws per state below 6~km and 6 draws otherwise. Complex-gain amplitudes (in dB) and phases are zero-mean Gaussian, and dipole misalignment takes a random sign per run in A1 and A2. Guarded block-split PLs cover all 8220 runs of M0, G1--G3, N5, and X1. Geometry-robust unions cover 2008 runs: four near/mid draws and one far draw in G1--G3 and X1 (319 each). In M0, two near/mid draws and one far draw are evaluated across all four classes (183 each). Tolerance bounds are $R_p=175$~m (G1), $R_p=350$~m (G2), $R_a=17.5^\circ$ (G3), and $R_p=175$~m with $R_a=10.5^\circ$ (X1). Moment-union PLs ($|\varphi|\le15^\circ$) cover all near/mid runs and one far draw in A1 and A2 (1135 each, 2270 total), plus 183 M0 runs.

\subsection{Radius Sweep}
For numerical stability, radial evaluation of \eqref{eq:sup} works in the log domain using $S(\xi)=-\log E(\xi)$. Equivalently, $E(\xi)\ge1/\alpha$ corresponds to $S(\xi)\le\log\alpha$, and radii in $\mathcal{R}$ are swept in ascending order. At each radius $r$, $S(\xi)$ is first evaluated at all 43\,200 dictionary states outside radius $r$. This sweep yields search seeds and a lower bound on $\sup S(\xi)$. Constrained multistart sequential least-squares programming then starts from boundary points at eight azimuths (under $\hat{\theta}$ and $\hat{\theta}+\pi$), the time-reversed estimate, and 10 dictionary seeds. Optimization at radius $r$ stops immediately once any candidate satisfies $S(\xi)>\log\alpha$. The smallest radius with no such candidate defines the PL.

\subsection{Geometry-Robust and Moment Unions}
For \eqref{eq:union}, minimizing $E(\xi;\delta)$ over $\Delta$ is equivalent to maximizing $S(\xi;\delta)=-\log E(\xi;\delta)$. Up to four coordinate-ascent rounds alternate between trajectory optimization (at fixed geometry) and inner geometry maximization. Lateral medium homogeneity simplifies that inner maximization over $\Delta$. Specifically, shifting station $s$ by $\mathbf{p}_s$ produces the same field as shifting the source by $-\mathbf{p}_s$. Electrode rotation is approximated by combining orthogonal unit responses before exact forward evaluation. Inner maximization combines lattice search with Levenberg--Marquardt refinement on the three strongest stations, a quadratic model on the remaining stations, and exact forward evaluation. Every evaluated trajectory with $S(\xi;\delta)>\log\alpha$ is stored as a confirmed member of $\mathcal{C}_{\mathrm{rob}}(\mathbf{y})$. Confirmed members keep smaller radii open and seed searches at larger radii.

Before the radial sweep, independent geometry seeding fits trajectories across 42--82 fixed perturbation designs per tolerance class. These designs span extreme and random geometries of the three dominant stations, random all-station geometries, and inner maximizers at full- and half-data estimates. Each fit starts from $\hat{\xi}$ and its time reversal using trust-region least squares (at most 160 evaluations). Any fit with $S(\xi;\delta)>\log\alpha$ under its exact perturbed template becomes a confirmed member, and the six best fits seed the sweep. Moment unions in Section~\ref{sec:robust-results} use the same search seeded at $\pm15^\circ$ and $\pm7.5^\circ$.

Near the stations, geometry seeding prevents missing secondary lobes under perturbed templates. Across 2008 union runs, seeding enlarges 49 PLs (48 near-band and 1 mid-band) with zero misleading outputs. It eliminates missed secondary lobes and ensures deterministic, machine-independent bounds.

\subsection{Independent Verification}
Issued PLs and test statistics are verified via independent recomputation. Dense-grid rechecks find zero unrejected states outside 280 issued PLs (62 nominal, 90 mismatch, 54 geometry-union, and 74 moment/noise/SNR PLs). Stratified rechecks of 1000 nominal PLs and continuous reoptimization of the 30 tightest-margin cases find zero violations. The search-failure rate is thus bounded below 0.38\% (Wilson 95\% limit). Across 48 geometry states, inner maximization matches a dense grid within 0.17~nat without falling below the true-geometry value. Across 36 moment-union states, it matches a $0.005^\circ$ grid without falling below the true-misalignment value. Across all 4016 union and 16\,440 block-split PLs (both $\alpha$ levels), zero covered true states fall outside their PL. Finally, all 1370 M0 PLs match across computers. Empirical R1 and R2 covariances also agree with the declared matrices within a maximum entrywise deviation of $0.013\sigma_0^{2}$.

\section{Detailed Analysis of the Mismatch Study}
\label{app:mismatch}

Near-band errors of all 23 single-factor response-mismatch scenarios in Table~\ref{tab:mismatch} (plus reference M0) are decomposed via \eqref{eq:split} in Table~\ref{tab:split}. The residual share equals the rise in $R$ above paired M0 divided by $E_{\perp}$. Medians are reported over the 624 near-band runs per scenario, with residual shares taken over runs having $E_{\perp}\ge10$~nat. In L5 and L6, no near-band run reaches $E_{\perp}\ge10$~nat, leaving the residual share blank. Seawater and shallow-sediment conductivity shifts (C1--C3) alter responses by 10\%--16\%. Beyond 3~km, coefficient profiling absorbs over 99.99\% of error energy (median unabsorbed fraction $\le1.3\times10^{-5}$), preserving 100\% coverage. Within 3~km, small remainders act via state shifts and lower coverage to 59.9\%--67.8\%. Median errors stay at 19--25~m, however, with zero misleading outputs.

The remaining perturbations in Table~\ref{tab:split} fall into four groups. Station offsets (G0--G2), azimuth errors (G3), 1-dB station gains (S1), and sediment-thickness shifts (L1, L2) leave at most 11.7\% in the residual. These state-shift errors therefore cause silent near-band misleading outputs with few GOF alarms. Combined amplitude--phase station gains (S3, S4) split nearly evenly (50.0\%--57.5\% residual). In contrast, deep-resistivity shifts (C4, C5), 300-$\Omega\cdot$m layer-top shifts (L3, L4), channel gains (G4, S6), and 2-dB station gains (S5) leave 63.6\%--85.6\% in the residual. High residual energy triggers frequent GOF alarms alongside any bias. Finally, pure station phases (S2, 99.8\% residual), common gain S0, and deep-layer thickness changes (L5, L6) yield zero misleading outputs.

\begin{table}[!t]
\centering
\caption{Orthogonal Decomposition of the Response Error in the Near Band (624 Runs per Scenario, $\alpha=0.05$)}
\label{tab:split}
\tablefont
\setlength{\tabcolsep}{4pt}
\begin{tabular}{@{}lrrrrrr@{}}
\toprule
ID & \makecell{$E_{\perp}$\\(nat)} & \makecell{Residual\\share} & Coverage & \makecell{GOF\\alarm} & \makecell{Error\\(m)} & \makecell{Mis-\\leading} \\
\midrule
M0 & 0 & -- & 100\% & 0.2\% & 7 & 0 \\
\addlinespace
\multicolumn{7}{@{}l}{\textit{Seawater and seabed medium}} \\
C1 & 4.7 & 3.1\% & 59.9\% & 4.8\% & 23 & 0 \\
C2 & 1.6 & 2.1\% & 66.8\% & 1.8\% & 25 & 0 \\
C3 & 0.9 & 4.8\% & 67.8\% & 11.5\% & 19 & 0 \\
C4 & 21.8 & 85.6\% & 76.8\% & 25.6\% & 15 & 0 \\
C5 & 6.4 & 84.8\% & 88.8\% & 11.9\% & 9 & 0 \\
L1 & 1.1 & 7.5\% & 66.5\% & 14.7\% & 20 & 0 \\
L2 & 9.4 & 11.7\% & 48.9\% & 26.6\% & 39 & 49 \\
L3 & 3.8 & 77.5\% & 77.4\% & 12.7\% & 9 & 0 \\
L4 & 70.1 & 83.1\% & 60.6\% & 47.8\% & 23 & 6 \\
L5 & 1.4 & -- & 100\% & 0.3\% & 8 & 0 \\
L6 & 1.5 & -- & 100\% & 0.2\% & 8 & 0 \\
\addlinespace
\multicolumn{7}{@{}l}{\textit{Station geometry and channel gains}} \\
G0 & 30.2 & 0.0\% & 33.5\% & 0.2\% & 25 & 0 \\
G1 & 167 & 0.0\% & 12.3\% & 0.3\% & 53 & 48 \\
G2 & 653 & 0.1\% & 2.6\% & 1.8\% & 102 & 251 \\
G3 & 284 & 1.2\% & 9.9\% & 4.6\% & 70 & 163 \\
G4 & 67.7 & 63.6\% & 32.5\% & 38.9\% & 30 & 2 \\
S0 & 0 & -- & 100\% & 0.2\% & 7 & 0 \\
S1 & 8.8 & 5.4\% & 64.4\% & 2.1\% & 29 & 34 \\
S2 & 4.9 & 99.8\% & 99.7\% & 8.7\% & 8 & 0 \\
S3 & 18.2 & 57.5\% & 65.4\% & 9.8\% & 26 & 34 \\
S4 & 4.9 & 50.0\% & 83.0\% & 1.6\% & 16 & 0 \\
S5 & 90.8 & 67.2\% & 44.7\% & 34.6\% & 51 & 142 \\
S6 & 694 & 73.6\% & 8.3\% & 85.3\% & 74 & 147 \\
\bottomrule
\end{tabular}
\end{table}

The position component of the first-order shift $\Delta\xi$ closely predicts observed near-band errors. Across G1, G3, G4, S1, S3, S5, S6, L2, and L4, the Pearson correlation is 0.80--0.98. In G2, the correlation drops to 0.58. At 100~m RMS, station offsets exceed the linear regime. Near the array, nominal PLs mostly sit at the 0.1-km grid floor. The fraction of predicted shifts above 100~m tracks observed misleading rates (8.8\%, 45.0\%, and 31.6\% versus 7.7\%, 40.2\%, and 26.1\% in G1--G3). Every scenario without predicted shifts above 100~m yields zero misleading outputs.

Spatial coverage recovery at longer ranges follows critical onset SNR scaling \eqref{eq:critical-snr}. In G1, the near-band biasing error $\kappa_k\approx5.0\%$ gives $\gamma_{\mathrm{c},k}\approx 1.5\times10^{3}$, below the median half-record energy of $2.0\times10^{4}$, lowering coverage to 12.3\%. In the mid band, $\kappa_k\approx2.6\%$ yields $\gamma_{\mathrm{c},k}\approx 5.6\times10^{3}$, above the median half-record energy of $2.0\times10^{2}$, keeping coverage at 99.4\%. Similarly, a four-order-of-magnitude energy drop restores G3 coverage from 9.9\% near the array to 100\% beyond 9~km. In G0, 66.5\% of near-band runs lose true-state coverage, but biases stay below 95~m (within the 0.1-km PL grid floor), causing zero misleading outputs.

\end{document}